\documentclass{article}

\makeatletter
\def\input@path{{icml/}}
\makeatother

\usepackage{microtype}
\usepackage{graphicx}
\usepackage{subcaption}
\usepackage{booktabs}
\usepackage{xurl}
\usepackage{hyperref}

\usepackage{tabularx}
\usepackage{enumitem}
\usepackage{algorithm}
\usepackage{algorithmic}
\usepackage{float}
\usepackage[preprint]{icml2026}
\hypersetup{pdfsubject={Conformal inference on success counts}}
\ClearShipoutPicture

\usepackage{amsmath,amssymb,amsthm,mathtools}
\usepackage{bbm}
\usepackage{tikz}
\usepackage[capitalize,noabbrev]{cleveref}

\theoremstyle{definition}

\newtheorem{definition}{Definition}
\newtheorem{condition}{Condition}

\theoremstyle{plain}
\newtheorem{lemma}{Lemma}

\newtheorem{theorem}{Theorem}
\newtheorem{corollary}{Corollary}

\theoremstyle{remark}
\newtheorem{remark}{Remark}

\newcommand{\calH}{\mathcal H}

\newcommand{\PP}{\mathbb P}

\newcommand{\one}{\mathbbm{1}}
\newcommand{\Unif}{\mathrm{Unif}}

\icmltitlerunning{Conformal Inference on Success Counts}

\begin{document}
\twocolumn[
  \icmltitle{Conformal Inference on Success Counts: From Tests to Design}
  \icmlsetsymbol{equal}{*}
  \begin{icmlauthorlist}
    \icmlauthor{Yechen Fang}{equal,mcgill,mila}
    \icmlauthor{Rayane Laabid}{equal,mcgill,mila}
    \icmlauthor{Christine Shen}{mcgill,mila}
    \icmlauthor{Hui Zou}{jhu}
    \icmlauthor{Sean Xiang Yu}{lilly}
    \icmlauthor{Archer Yi Yang}{mcgill,mila}
  \end{icmlauthorlist}
  \icmlaffiliation{mcgill}{Department of Mathematics and Statistics, McGill University}
  \icmlaffiliation{mila}{Mila}
  \icmlaffiliation{jhu}{Department of Applied Mathematics and Statistics, Johns Hopkins University}
  \icmlaffiliation{lilly}{Eli Lilly and Company}
  \icmlcorrespondingauthor{Archer Yi Yang}{archer.yang.yi@gmail.com}
  \icmlkeywords{Hypothesis testing, conformal inference, conformal p-values, batch design}
  \vskip 0.3in
]
\printAffiliationsAndNotice{\icmlEqualContribution}

\begin{abstract}
Many screening experiments require several \emph{hits},
that is, candidates whose outcomes meet a prespecified
criterion.
We introduce two conformal procedures for planning these
experiments before the candidate outcomes are observed.
Given a target number of hits, \emph{A-Hit} determines
when to stop adding candidates to a sequence.
It reports the first sequence length at which the data
provide sufficient evidence that the sequence contains
at least the target number of hits.
For a fixed-size batch candidate sequence, \emph{B-Hit} reports the largest
integer \(c\) for which the data provide sufficient
evidence that the batch contains at least \(c\) hits.
Both procedures use prediction scores and labeled
calibration data to test nested hypotheses about the
number of hits.
We construct conformal \(p\)-values for these tests
without enumerating the possible locations of the hits.
Under exchangeability, each procedure controls the
probability of overstating the number of hits in finite
samples.
Empirical error rates stay below the nominal levels in
our simulations.
We also illustrate both procedures in molecular screening.
\end{abstract}

\section{Introduction}
\label{sec:introduction}

In molecular screening, a compound is a \emph{hit} if its
biological activity exceeds a prespecified threshold.
Suppose we have predictions for twenty compounds but have
yet to measure their activities.
If we need five hits, should we stop adding compounds or
add a twenty-first?
If we can test only these twenty, what is the largest
number of hits the data support?

Researchers use machine learning to screen compounds
for biological activity
\citep{stokes2020antibiotic,liu2023antibiotic,wong2024antibiotics}
and quantify uncertainty in molecular property predictions
\citep{ryu2019bayesian,scalia2020uncertainty,soleimany2021evidential}.
Conformal inference \citep{vovk2005algorithmic} combines
predictions with calibration data.

\citet{jin2023selection} use conformal \(p\)-values
\citep{bates2023outliers} to select individual candidates
while controlling the false discovery rate.
\citet{bai2025multivariate} extend conformal selection to
settings where each candidate must satisfy several criteria.
Here, we ask how many candidates satisfy a given criterion
without having to identify which ones do.

TxConformal \citep{jin2026txconformal} ranks candidates by
their individual conformal \(p\)-values and determines how
many to select for a target number of true positives.
Batch Predictive Inference \citep{lee2024batch} constructs
prediction sets for functions of unobserved responses,
including sums of binary responses.
ConfHit \citep{laghuvarapu2026confhit} uses nested tests
to assess whether a batch of generated candidates contains
at least one hit.

We extend this approach by testing the null hypothesis
that a sequence contains fewer than a specified number
of hits.
Varying the sequence length or the target yields two
families of nested hypotheses.

\emph{A-Hit} (Adaptive Hit Count Inference) fixes the target
and adds candidates in their given order.
It stops adding candidates and reports the first sequence
length at which the test rejects the null hypothesis.
If the budget is exhausted without a rejection, A-Hit
makes no claim.
\emph{B-Hit} (Batch Hit Count Inference) fixes the batch
and tests every target from one to the batch size.
It reports the largest target for which the test rejects
the null hypothesis, or zero if no test rejects.
A report of five supports a claim of \emph{at least} five hits.

For a target of one, the null hypothesis rules out all hits.
For a target of two, it allows a single hit anywhere in
the sequence, and its location can affect the \(p\)-value.
We use calibration data to restrict the possible hit counts
and adjust the \(p\)-value for the risk of excluding the
true count.
For the mean or maximum prediction score, we show that
at most one hypothetical assignment of hits is needed.

We allocate the significance level across tests to account
for the choice of sequence length or hit count.
Under exchangeability, A-Hit controls the probability of
stopping with fewer hits than required, and B-Hit controls
the probability of reporting more hits than the batch
contains.

\section{Background and Problem Setup}\label{sec:background}
\paragraph{Problem Setup}
Let $X\in\mathcal X$ be a $p$-dimensional feature vector, e.g., the molecular structure, and let $Y\in\{0,1\}$ be its binary response.
We call $Y=1$ a \emph{hit} and $Y=0$ a \emph{non-hit}. We observe a training dataset
$\mathcal{D}_{\text{pre}} = \{(X_i, Y_i)\}_{i=1}^{n_0}$, used to train a prediction model
$\hat f:\mathcal X\to\mathbb R$, and a calibration dataset
$\mathcal D_{\mathrm{cal}}=\{(X_i,Y_i)\}_{i=1}^{n}$. We separate model fitting from calibration, as in
split conformal prediction
\citep{papadopoulos2002inductive,lei2018distribution}. A generative model produces a test dataset
$\mathcal D_{\mathrm{test}}=\{(X_{n+i}, Y_{n+i})\}_{i=1}^{N}$ of size \(N \in \mathbbm{N^+}\),
whose oracle responses $Y_{n+1},\ldots,Y_{n+N}$
are unobserved.
We assume that \(\{(X_{n+i},Y_{n+i})\}_{i=1}^{N}\)
are i.i.d. (this assumption can be relaxed to exchangeability)
and are independent of \(\mathcal D_{\text{pre}}\).

\paragraph{A-Hit (Adaptive Hit Count Inference).}
A-Hit addresses the following design problem: determine when to stop adding candidates to the sequence and report the first sequence length at which the data provide sufficient statistical evidence that the sequence contains at least \(c\) hits, without requiring knowledge of which candidates are hits. Specifically, for a target hit count
\(c\in\{1,\ldots,N\}\), we ask whether the candidate sequence with \(k\) test observations $X_{n+1},\dots,X_{n+k}$ $(k\geq c)$ contains at least $c$ hits among its corresponding unobserved responses $Y_{n+1},\dots,Y_{n+k}$. We use $S_k:=\sum_{j=1}^{k}Y_{n+j}$ to denote the number of hits among these candidate observations and address this question by testing the null hypothesis:
    \begin{equation}
    \calH_{0,k}:=\{S_k<c\}
    \quad\text{vs.}\quad
    \calH_{1,k}:=\{S_k\ge c\}.
    \label{eq:ahit-hypotheses}
\end{equation} Note that $k$ must be greater than or equal to $c$ for the hypothesis to be well-defined.
If the test against $\mathcal H_{0,k}$ is not rejected, we add one additional candidate observation $X_{n+k+1}$ to the sequence and test $\mathcal H_{0,k+1} := \{S_{k+1}<c\}$. The above procedure will be sequentially performed for $k\in\{c,c+1,\dots,N\}$ until $\mathcal H_{0, k}$ is rejected, i.e., until we find significant evidence that the current candidate sequence contains at least $c$ hits. In other words, we sequentially test against the following nested hypotheses
$\calH_{0,c}
    \supseteq
    \calH_{0,c+1}
    \supseteq
    \cdots
    \supseteq
    \calH_{0,N}
    \label{eq:batch-confhit-null-nesting}$
until we reach the smallest $k$ such that $H_{0,k}$ is rejected. We denote this smallest sequence length \(k\) by $\hat k
    :=
    \min\bigl\{
        k\in\{c,\ldots,N\}:
        \mathcal H_{0,k}\text{ is rejected}
    \bigr\}$. Throughout, we adopt the convention
\(\min\varnothing=\max\varnothing=0\). Every $\mathcal H_{0, k'}$ is not rejected if $k'<\hat k$. We aim to control the false rejection rate (Type-I error) below level $\alpha \in (0,1)$:
\begin{equation}
\PP(\text{reject} \ \mathcal H_{0,\hat k}, \mathcal{H}_{0,\hat k})=\PP\left(
        \hat k\ge c,\;
        S_{\hat k}<c
    \right)
    \le\alpha.
    \label{eq:batch-confhit-objective}
\end{equation}
In A-Hit, the target sequence length is determined adaptively
by the test results: we continue adding candidate observations
when the current null hypothesis is not rejected and stop
at the first rejection or when the budget
\(N\) is reached.

\paragraph{B-Hit (Batch Hit Count Inference).} B-hit consider a different design problem:
for a fixed sequence (batch) of size \(N\), we determine what the maximum number of hits in such a sequence is with sufficient statistical evidence. This leads to another procedure in which
$X_{n+1},\ldots,X_{n+N}$ form a fixed-size candidate sequence and we use $S_N
    :=
    \sum_{j=1}^{N}Y_{n+j}$ to denote the total number of hits in this sequence. B-Hit addresses the design problem of identifying the maximum number \(c\) of hits by testing the following null hypothesis sequentially for $c\in\{1,\ldots,N\}$:
\begin{equation}
    \calH_{0,c}:=\{S_N<c\}
    \quad\text{vs.}\quad
    \calH_{1,c}:=\{S_N\ge c\}.
    \label{eq:bhit-hypotheses}
\end{equation}
For each \(c<N\), regardless of whether
\(\mathcal H_{0,c}\) is rejected, we increase the
candidate hit count to \(c+1\) and test
\(\mathcal H_{0,c+1}=\{S_N<c+1\}\).
Rejecting \(\mathcal H_{0,c}\) provides significant
evidence that the batch sequence contains at least
\(c\) hits. Similar to A-Hit, we sequentially test the nested hypotheses
$\calH_{0,1}\subseteq\calH_{0,2}\subseteq\cdots\subseteq\calH_{0,N}$. We denote this largest identified  hit count \(c\) by $\hat c
    :=
    \max\bigl\{
        c\in\{1,\ldots,N\}:
        \mathcal H_{0,c}\text{ is rejected}
    \bigr\}$.
Every
\(\mathcal H_{0,c'}\) with \(\hat c<c'\le N\) is not rejected. Similar to A-Hit, we aim to control the false rejection rate at level $\alpha \in (0,1)$:
\begin{equation}
\begin{aligned}
    &\PP\!\left(
        \text{reject }\calH_{0,\hat c},\;
        \calH_{0,\hat c}
    \right)
    =
    \PP\!\left(
        S_N<\hat c
     \right)
    \le\alpha.
\end{aligned}
    \label{eq:fixed-batch-objective}
\end{equation}
In B-Hit, \(N\) is fixed
in advance, while the target candidate hit count \(\hat c\)
is determined by the test results. Table~\ref{tab:ahit-bhit-comparison} summarizes what each procedure
fixes in advance, what it determines from the test results, and the
corresponding Type-I error guarantee.

\begin{table}[H]
\centering
\caption{Comparison of A-Hit and B-Hit.}
\label{tab:ahit-bhit-comparison}
\footnotesize
\setlength{\tabcolsep}{3pt}
\renewcommand{\arraystretch}{1.15}
\begin{tabularx}{\columnwidth}{
    @{}
    >{\raggedright\arraybackslash}p{0.17\columnwidth}
    >{\raggedright\arraybackslash}X
    >{\raggedright\arraybackslash}X
    @{}
}
\toprule
& \textbf{A-Hit} & \textbf{B-Hit} \\
\midrule

Seq. length
& Increases  $k=c,\ldots,N$
& Fixed at $N$ \\

Hit count
& Fixed at $c$
& Increases  $c=1,\ldots,N$ \\
\addlinespace

Target
& $\displaystyle
  \hat k:=
  \min_{\substack{
      k=c,\ldots,N\\
      \mathcal H_{0,k}\text{ rejected}
  }} k$
  \par\smallskip
& $\displaystyle
  \hat c:=
  \max_{\substack{
      c=1,\ldots,N\\
      \mathcal H_{0,c}\text{ rejected}
  }} c$
  \par\smallskip
  \\
\addlinespace

Guarantee
& $\mathbb P(\hat k\ge c,\;S_{\hat k}<c)\le\alpha$
& $\mathbb P(S_N<\hat c)\le\alpha$ \\

\bottomrule
\end{tabularx}
\end{table}

\section{A-Hit: Adaptive Hit Count Inference}
\label{sec:extension}

In this section, we introduce the A-Hit procedure
and its theoretical guarantees.
We first describe how A-Hit uses conformal \(p\)-values for
the null hypotheses in \eqref{eq:ahit-hypotheses}
to identify the smallest candidate sequence length
that contains at least
\(c\) hits.  We then show how to exactly construct
these \(p\)-values.

\subsection{From Tests to Design}
\label{sec:extension-design}

To formulate the A-Hit procedure, we test each hypothesis \(\calH_{0,k}\) in
\eqref{eq:ahit-hypotheses}  sequentially using the corresponding conformal \(p\)-value \(p_k\in[0,1]\). Each hypothesis tests whether a candidate sequence of fixed length \(k\)
contains at least \(c\) hits.
We require \(p_k\) to satisfy the following condition.

\begin{condition}[Conservativeness of $p_k$ for A-Hit]
\label{cond:extension-pvalues}
\label{cond:extension-conservativeness}
For every fixed \(k\in\{c,\ldots,N\}\) and \(\alpha\in[0,1]\),
\begin{equation}
    \PP\!\left(p_k\le\alpha,\;\calH_{0,k}\right)\le\alpha.
    \label{eq:extension-general-validity}
\end{equation}
\end{condition}

In Section~\ref{sec:extension-oracle}, we introduce an oracle
\(p\)-value \(p_k \coloneqq p_{k}^{\star}\)
that requires the unobserved candidate responses \(Y\).
In Section~\ref{sec:extension-practical-pvalue}, we discuss how to construct
a practical \(p\)-value \(p_k \coloneqq \hat p_{k}\)
that can be computed without observing these responses.

\begin{remark}[Clarification on conservativeness]
\label{rem:extension-joint-validity}
The conservativeness described in~\ref{cond:extension-conservativeness}
differs from the conventional
notion of statistical conservativeness, which is not
conditional on \(\calH_{0,k}\).
Here, \(\calH_{0,k}=\{S_k<c\}\) is a random event
determined by
\(Y_{n+1},\ldots,Y_{n+k}\).
Consequently, the standard form of conservativeness does
not hold in this context.
\end{remark}

We now describe how A-Hit uses the conformal
\(p\)-values \(p_k\), \(k\in\{c,\ldots,N\}\), sequentially to determine
when to stop adding candidates to the sequence.
Specifically, we aim to identify \(\hat k\), the smallest
candidate sequence length \(k\) for which \(\calH_{0,k}\)
is rejected.
To control the false rejection rate in
\eqref{eq:batch-confhit-objective} at level \(\alpha\),
we reject \(\calH_{0,k}\) if \(p_k\le \alpha/(N-c+1)\) at each sequence length \(k\).
The set of rejected candidate sequence lengths is therefore
\begin{equation}
    \mathcal R_{\alpha}
    :=
    \left\{
        k\in\{c,\ldots,N\}:
        p_k\le\frac{\alpha}{N-c+1}
    \right\}.
    \label{eq:extension-selection}
\end{equation}
We return
\(\hat k=\min\mathcal R_\alpha\) as defined in
Section~\ref{sec:background}.
The complete procedure is summarized in
Algorithm~\ref{alg:ahit-overview}.

\begin{algorithm}[H]
\small
\caption{A-Hit: Adaptive Hit Count Inference}
\label{alg:ahit-overview}
\begin{algorithmic}[1]
\REQUIRE \(\mathcal D_{\mathrm{cal}}\);
    \(X_{n+1},\ldots,X_{n+N}\);
    \(c,N,\alpha\).
\ENSURE \(\hat k\),
    with \(\hat k=0\) if no rejection occurs.

\STATE Initialize \(k:=c\).
\WHILE{\(k\le N\)}
    \STATE Construction of \(p\)-values:
        Compute \(p_k\)
        using
        \(\mathcal D_{\mathrm{cal}}\)
        and
        \(X_{n+1},\ldots,X_{n+k}\).

    \STATE Design:
        Set
        \(\mathcal R_{\alpha}
        :=\left\{j\in\{c,\ldots,k\}:
        p_j\le\frac{\alpha}{N-c+1}\right\}\).

    \IF{\(\mathcal R_{\alpha}\ne\varnothing\)}
        \STATE Return \(\hat k:=\min\mathcal R_{\alpha}\).
        \text{Go to line~9.}
    \ENDIF

    \STATE Set \(k:=k+1\).
\ENDWHILE
\end{algorithmic}
\end{algorithm}

The following theorem establishes that A-Hit controls
the false rejection rate. Proof of the theorem is provided in
Appendix~\ref{sec:proofs-extension}.
\begin{theorem}[A-Hit guarantee]
\label{thm:extension-main}
Suppose that \(p_k\) satisfies
Condition~\ref{cond:extension-conservativeness}
for every \(k\in\{c,\ldots,N\}\) with
\(\PP(\calH_{0,k})>0\).
For any \(\alpha\in(0,1)\), the output \(\hat k\) of
Algorithm~\ref{alg:ahit-overview} satisfies the guarantee
in \eqref{eq:batch-confhit-objective}.
\end{theorem}

\subsection{Oracle \(p\)-value.}
\label{sec:extension-oracle}

We now discuss how to construct a conformal \(p\)-value
for testing \(\calH_{0,k}\) in \eqref{eq:ahit-hypotheses}.
We first introduce a naive conformal \(p\)-value based only
on the prediction scores
\(\{\hat f(X_i)\}_{i=1}^{n+k}\)
of the \(n\) calibration observations and the first
\(k\) candidate observations.
Building on this idea, we then construct an oracle
conformal \(p\)-value, which assumes that the
candidate responses \(Y_{n+1},\ldots,Y_{n+k}\) in
\(\mathcal D_{\mathrm{test}}\) are known.
We show how incorporating these responses into the
construction of the \(p\)-value can increase power.
Later in Section~\ref{sec:extension-practical-pvalue},
we describe how we construct a practical \(p\)-value
without the information of the responses.

For the test against
\(\calH_{0,k}\),
let \(T_k(A)\) denote a feature-based,
permutation-invariant test statistic for a set \(A\) of \(k\) observation indices, using the prediction
scores \(\{\hat f(X_i):i\in A\}\). A larger score of \(\hat f(x)\) indicates that
\(x\) is more likely to be a hit (\(Y=1\)).
One may use
\(T_k(A):=\max_{i\in A}\hat f(X_i)\).
Intuitively, \(T_k(A)\) summarizes the model predictions
for the observations in \(A\), where larger values
provide evidence against \(\calH_{0,k}\).

To construct a conformal \(p\)-value for testing
\(\calH_{0,k}\),
we use the idea of permutation testing \citep{hemerik2018exact} to reassign
the \(n+k\) pooled observations, $\mathcal D_{\mathrm{cal}}=\{(X_i,Y_i)\}_{i=1}^{n}$
and \(\{(X_{n+i},Y_{n+i})\}_{i=1}^{k}\),
to the \(n\) calibration positions and the \(k\) candidate
positions \(\mathcal I_k:=\{n+1,\ldots,n+k\}\).
To describe the possible assignments for the candidate
positions, let
\(\mathcal A_k
    :=\{A\subseteq\{1,\ldots,n+k\}:|A|=k\}\). Thus,
\(\lvert\mathcal A_k\rvert=\binom{n+k}{k}\).
Each \(A\in\mathcal A_k\) represents one possible choice
of the \(k\) observations assigned to the candidate
positions \(\mathcal I_k\).

Enumerating all \(\lvert\mathcal A_k\rvert\)
assignments is infeasible for large \(n\) and \(k\).
We therefore fix a prespecified integer \(R\ge1\) and draw
$A^{(1)},\ldots,A^{(R)}
    \stackrel{\mathrm{i.i.d.}}{\sim}
    \Unif(\mathcal A_k)$.
For each subset \(A^{(r)}\), we compute
\(T_k(A^{(r)})\) and then compare this value with the test statistic of the observed candidate sequence \(T_k(\mathcal I_k)\).

\paragraph{Naive conformal \(p\)-value.}
A simple construction of the conformal \(p\)-value is to count every sampled subset
\(A^{(r)}\) satisfying
\(T_k(A^{(r)})\ge T_k(\mathcal I_k)\).
This gives the naive conformal \(p\)-value
\begin{equation}
    p_{k,\mathrm{naive}}
    :=
    \frac{1}{R+1}\!
    \Biggl[
        1+
        \sum_{r=1}^{R}\!
        \one\!\left\{
            T_k(A^{(r)})\!\ge\! T_k(\mathcal I_k)
        \right\}
    \Biggr].
    \label{eq:extension-naive-pvalue}
\end{equation}

Under exchangeability of the pooled observations,
\(p_{k,\mathrm{naive}}\) satisfies
Condition~\ref{cond:extension-conservativeness}.
However, among the sampled subsets \(A^{(r)}\)
satisfying \(T_k(A^{(r)})\ge T_k(\mathcal I_k)\),
some may already contain at least \(c\) hits.
These subsets are inconsistent with \(\calH_{0,k}\), but still contribute
to the numerator of \eqref{eq:extension-naive-pvalue}.
Including these subsets can make the \(p\)-value
overly conservative and reduce power.

\paragraph{Oracle conformal \(p\)-value.}
To increase power, we propose to exclude these subsets
from the numerator of \eqref{eq:extension-naive-pvalue}.
Suppose that the candidate responses
\(Y_{n+1},\ldots,Y_{n+k}\) in
\(\mathcal D_{\mathrm{test}}\) are known.
We can then compute the oracle conformal \(p\)-value
\begin{equation}
\begin{aligned}
    p_{k}^{\star}(Y)
    &:=
    \frac{1}{R+1}
    \Biggl[
        1+
        \sum_{r=1}^{R}
        \one\!\left\{
            \sum\nolimits_{i\in A^{(r)}}Y_i< c
        \right\}
    \\
    &\qquad\qquad\quad
        \times
        \one\!\left\{
            T_k(A^{(r)})\ge T_k(\mathcal I_k)
        \right\}
    \Biggr],
\end{aligned}
\label{eq:extension-oracle-pvalue}
\end{equation}
building on the
conformal inference framework
\citep{vovk2005algorithmic,laghuvarapu2026confhit, phipson2010permutation,hemerik2018exact}. The construction in \eqref{eq:extension-oracle-pvalue}
ensures the conservativeness of \(p_{k}^{\star}\)
for each fixed \(k\).
The following lemma formalizes this result.
\begin{lemma}[Oracle \(p\)-value conservativeness]
\label{lem:extension-oracle-validity}
For every fixed
\(k\in\{c,\ldots,N\}\) and prespecified integer \(R\ge1\), if the pooled observations \(\{(X_i,Y_i)\}_{i=1}^{n+k}\) are exchangeable,
then \(p_k^\star(Y)\) satisfies~\ref{cond:extension-conservativeness}.
\end{lemma}

For the same sampled subsets
\(A^{(1)},\ldots,A^{(R)}\), we have $p_k^\star(Y)\le p_{k,\mathrm{naive}}.$
The proof of Lemma~\ref{lem:extension-oracle-validity}
and a detailed comparison of the two \(p\)-values
are given in Appendix~\ref{sec:proofs-extension}.
There, we also explain how the construction of
\(p_k^\star(Y)\) relates to conformal selection for
individual candidates \citep{jin2023selection}.

\subsection{Practical \(p\)-value.}
\label{sec:extension-practical-pvalue}
The naive \(p\)-value \(p_{k,\mathrm{naive}}\)
in \eqref{eq:extension-naive-pvalue}
can be computed directly using the prediction scores.
However, the oracle \(p\)-value \(p_k^\star(Y)\)
in \eqref{eq:extension-oracle-pvalue}
requires the values of the unobserved candidate responses
\(Y_{n+1},\ldots,Y_{n+k}\).
We now discuss how to construct a practical
conformal \(p\)-value without observing these responses. Let
\(y=(y_1,\ldots,y_{n+k})\in\{0,1\}^{n+k}\)
denote a candidate response realization of all \(n+k\) pooled
binary responses.
The first \(n\) coordinates correspond to the observed
calibration responses, while the remaining \(k\)
coordinates represent a realization of
the unobserved candidate responses.

To construct the practical conformal \(p\)-value,
a simple valid choice is to maximize \(p_{k}^{\star}(y)\)
over all realizations \(y\) that retain the observed calibration
responses and satisfy \(\calH_{0,k}\).
However, setting all candidate responses to zero gives the
largest \(p\)-value, which can make the test overly conservative.
To address this issue, we restrict the maximization to a feasible set
\(F_k\subseteq\{0,1\}^{n+k}\) satisfying the following  condition.
\begin{definition}[Feasible-set coverage]
\label{def:extension-feasible-coverage}
For a fixed \(k\in\{c,\ldots,N\}\) and
\(\delta\in[0,1)\), a feasible set \(F_k\), constructed
from the observed calibration data
\(\mathcal D_{\mathrm{cal}}\) and candidate features
\(\{X_{n+1},\ldots,X_{n+k}\}\), satisfies the coverage
condition at error level \(\delta\) if
\begin{equation}
    \PP\!\left(
        (Y_1,\ldots,Y_{n+k})\notin F_k,\;
        \calH_{0,k}
    \right)
    \le\delta.
    \label{eq:extension-feasible-coverage}
\end{equation}
\end{definition}
To preserve~\ref{cond:extension-conservativeness}, we define the practical conformal
\(p\)-value by maximizing \(p_{k}^{\star}(y)\)
over \(F_k\)
and adding the prespecified error allowance
\(\delta\in[0,1)\):
\begin{equation}
    \hat p_{k}
    :=\max_{y\in F_k}p_{k}^{\star}(y)+\delta,
    \qquad F_k\ne\varnothing.
    \label{eq:extension-practical-pvalue}
\end{equation}
The maximization term \(\max_{y\in F_k}p_{k}^{\star}(y)\)
gives the most conservative oracle \(p\)-value among
all feasible response realizations in \(F_k\).
If the true response vector \((Y_1,\ldots,Y_{n+k})\) belongs to \(F_k\),
this maximum is at least
\(p_{k}^{\star}(Y)\).

The added term \(\delta\) is a hyperparameter that can be chosen in advance
or tuned using independent data. It controls the possibility that \(F_k\) excludes the true response vector
while \(\calH_{0,k}\) holds. Increasing \(\delta\) may allow a smaller feasible set and thus reduce
\(\max_{y\in F_k}p_{k}^{\star}(y)\), but it also
increases the additive term \(\delta\) in \(\hat p_{k}\).
Choosing \(\delta\) therefore requires balancing
these two effects.
We examine the effects of different values of \(\delta\)
through simulations in Appendix~\ref{app:delta-sensitivity}.

The following theorem establishes that the practical
conformal \(p\)-value preserves conservativeness.

\begin{theorem}[Practical \(p\)-value conservativeness]
\label{thm:extension-practical-validity}
Under exchangeability of pooled observations \(\{(X_i,Y_i)\}_{i=1}^{n+k}\), suppose that \(F_k\) satisfies
Definition~\ref{def:extension-feasible-coverage}. Then, for every fixed \(k\in\{c,\ldots,N\}\)
and \(R\ge1\),
\(\hat p_{k}\) satisfies~\ref{cond:extension-conservativeness}.
\end{theorem}

Now we will discuss how to construct \(F_k\) with
the required coverage.
First, we compute the number of calibration hits in the pooled sample.
We then construct a lower bound
on the unobserved candidate hit count and use this bound
to restrict the response realizations \(y\) in \(F_k\).

\paragraph{Calibration and candidate hit counts.}
Let \(C:=\sum_{i=1}^{n}Y_i\) denote the number of observed calibration hits in the pooled sample.
The number of unobserved candidate hits in the pooled sample is $S_k=\sum_{j=1}^{k}Y_{n+j}.$
Therefore, the total number of hits in the \(n+k\) pooled
observations is \(C+S_k\).
Let \([\mathcal Z_k]\) denote the unordered collection
\(\{(X_i,Y_i):i=1,\ldots,n+k\}\)
of pooled samples.
The following lemma gives the distribution of \(S_k\).

\begin{lemma}[Hypergeometric distribution of the candidate hit count]
\label{lem:extension-block-hypergeom}
Under the exchangeability condition in
Lemma~\ref{lem:extension-oracle-validity}, for every fixed
\(k\in\{c,\ldots,N\}\),
\begin{equation}
    S_k
    \mid
    [\mathcal Z_k]
    \sim
    \operatorname{Hypergeom}
    \bigl(
        n+k,\,
        C+S_k,\,
        k
    \bigr).
    \label{eq:extension-block-hypergeom}
\end{equation}
\end{lemma}

We next construct a lower bound on the candidate hit count in the pooled sample.
This bound excludes candidate response realizations
that contain too few candidate hits.
A possible realization \(y\in F_k\) is one that retains the
observed calibration responses, satisfies the null hypothesis,
and meets the lower bound.

\paragraph{Lower bound on the candidate hit count.}
The calibration hit count \(C\) is observed, but the candidate
hit count \(S_k\) is unknown. For a hypothetical value
\(s\in\{0,\ldots,k\}\) of \(S_k\), the pooled sample would
contain \(C+s\) hits among its \(n+k\) observations.
Under exchangeability, each set of
\(C+s\)  positions is equally likely to contain these hits.
Let \(X_k(s)\) be a random variable count how many of these hits are in the
\(k\) candidate positions. Then
\begin{equation}
    X_k(s)
    \sim
    \operatorname{Hypergeom}
    \bigl(
        n+k,\,
        C+s,\,
        k
    \bigr).
    \label{eq:extension-hypergeom}
\end{equation}
The lower-tail probability is
\begin{equation}
\begin{split}
    \PP\left(
        X_k(s)\le s
    \right)
    =
    \sum_{x=0}^{s}
    \frac{
        \binom{C+s}{x}
        \binom{n+k-C-s}{k-x}
    }{
        \binom{n+k}{k}
    }.
\end{split}
    \label{eq:batch-confhit-hypergeom-tail}
\end{equation}
A small probability indicates that the \(k\)
candidate positions would rarely
yield \(s\) or fewer hits.
We then exclude the hypothetical value \(s\)
if this probability is at most a prespecified
deterministic threshold \(\delta\), i.e.,
\(\PP(X_k(s)\le s)\le\delta\).
Here, \(\delta\in[0,1)\) is defined in
Definition~\ref{def:extension-feasible-coverage}.
The lower bound \(L_k\) on the unobserved candidate
hit count is the smallest \(s\)
that is not excluded:
\begin{equation}
    L_k
    :=
    \min\left\{
        s\in\{0,\ldots,k\}:
        \PP\left(
            X_k(s)\le s
        \right)
        >
        \delta
    \right\}.
    \label{eq:extension-lower-bound}
\end{equation}
By definition, \(S_k<L_k\) can occur only if \(S_k\) is excluded.
This gives the following coverage guarantee.
\begin{corollary}[Lower-bound coverage]
\label{cor:extension-block-coverage}
Under the conditions of
Lemma~\ref{lem:extension-block-hypergeom}, for every fixed \(k\in\{c,\ldots,N\}\),
\begin{equation}
\begin{aligned}
    &\PP(S_k<L_k)\le
    \PP\bigl(S_k\textnormal{ is excluded}\bigr)
    \\
    &\quad=
    \PP\!\left(
        \PP\!\left(X_k(S_k)\le S_k\right)
        \le\delta
    \right)\le
    \delta.
\end{aligned}
\label{eq:batch-confhit-block-coverage}
\end{equation}
\end{corollary}

\paragraph{Feasible set construction.}
Using this lower bound, for each
\(k\in\{c,\ldots,N\}\), we then define the feasible set
\begin{equation}
\begin{aligned}
    F_k:=\Bigl\{y\in\{0,1\}^{n+k}:\;&
        y_i=Y_i,\quad i=1,\ldots,n,\\
    &   S_k(y)\ge L_k, \quad S_k(y)<c\Bigr\}.
\end{aligned}
\label{eq:extension-feasible-set}
\end{equation}

\begin{remark}[Construction of \(F_k\)]
The first condition in \(F_k\) retains the observed
calibration responses.
The lower bound requires the candidate hit count
to be at least \(L_k\).
We also require the candidate response realization \(y\)
to satisfy \(\calH_{0,k}\). Appendix~\ref{app:ahit-two-block} gives an alternative construction
of \(F_k\). There, we partition the pooled observations into two blocks
based on their prediction scores and construct a lower bound
on the candidate hit count in each block.
\end{remark}

\begin{remark}[Coverage of \(F_k\)]
To establish the coverage of \(F_k\) in
Definition~\ref{def:extension-feasible-coverage}, we define $\mathcal E_k
    :=
    \left\{S_k\ge L_k\right\}.$
We then have $\PP(\mathcal E_k^c)
    =
    \PP(S_k<L_k)
    \le\delta.$
On \(\mathcal E_k\), the true candidate hit count
satisfies the lower bound.
If \(\calH_{0,k}\) also holds, the true response vector
therefore satisfies all the conditions defining \(F_k\), i.e.,
$\mathcal E_k\cap\calH_{0,k}
    \subseteq
    \left\{
        (Y_1,\ldots,Y_{n+k})\in F_k
    \right\}.$
Consequently,
$\PP\!\left(
        (Y_1,\ldots,Y_{n+k})\notin F_k,\;
        \calH_{0,k}
    \right)
    \le
    \PP(\mathcal E_k^c)
    \le\delta.$
This establishes
Definition~\ref{def:extension-feasible-coverage}.
The practical \(p\)-value therefore satisfies
the validity guarantee in
Theorem~\ref{thm:extension-practical-validity}.
\end{remark}

\subsection{Computational Efficiency}
\label{sec:extension-computation}

The practical \(p\)-value in
\eqref{eq:extension-practical-pvalue} requires maximizing
\(p_{k}^{\star}(y)\) over \(F_k\) and
there can be up to \(2^k\) possible response realizations.
We avoid searching this set by constructing a single
response realization \(y^\uparrow\) that preserves conservativeness.

When \(F_k\ne\varnothing\), keep the calibration response unchanged by setting
\(y_i^\uparrow=Y_i\) for \(i=1,\ldots,n\).
Assign binary response \(1\)
to the \(L_k\) candidate observations with the smallest
prediction scores \(\hat f(X_i)\).
To break ties, fix $\varepsilon>0$ and let
$\epsilon_i
    \stackrel{\mathrm{i.i.d.}}{\sim}
    \Unif([0,\varepsilon]), i=1,\ldots,n+N$.
We replace each prediction score \(\hat f_i:=\hat f(X_i)+\epsilon_i\) and the resulting prediction scores are almost surely distinct.
Assign response \(0\) to all remaining candidate observations.
Thus,
\begin{equation}
    \sum_{j=1}^{k}y^\uparrow_{n+j}=L_k.
    \label{eq:extension-upward-assignment}
\end{equation}
Since \(F_k\ne\varnothing\) implies
\(L_k\le c-1\), this realization also satisfies
the null constraint: $\sum_{j=1}^{k}y^\uparrow_{n+j}
    =L_k\le c-1.$
These conditions give \(y^\uparrow\in F_k\).
We therefore define the computationally efficient
alternative to \eqref{eq:extension-practical-pvalue} by
\begin{equation}
    \hat p_{k}^{\uparrow}
    :=p_{k}^{\star}(y^\uparrow)+\delta, F_k\ne\varnothing.
    \label{eq:extension-efficient-pvalue}
\end{equation}
We set \(\hat p_{k}=\hat p_{k}^{\uparrow}=\delta\)
when \(F_k=\varnothing\).
Otherwise, \(p_{k}^{\star}(y^\uparrow)\)
can be evaluated directly as described in
Section~\ref{sec:extension-oracle},
using only the single response realization \(y^\uparrow\). Appendix~\ref{app:ahit-efficient-computation} gives the conservativeness
guarantee for \(\hat p_{k}^{\uparrow}\).

Given the score ordering and the lower bound \(L_k\),
constructing the candidate responses costs \(O(k)\).
When one evaluation of \(T_k\) costs \(O(k)\),
both \(\hat p_k^\uparrow\) and the naive \(p\)-value
\(p_{k,\mathrm{naive}}\) in \eqref{eq:extension-naive-pvalue}
can be evaluated in \(O(Rk)\) time for each fixed \(k\).
The total cost of evaluating \(\hat p_k^\uparrow\)
over \(k=c,\ldots,N\) is therefore \(O(RN^2)\),
without enumerating \(F_k\).
The computationally efficient construction is summarized
in Algorithm~\ref{alg:ahit-efficient}.
\begin{algorithm}[t]
\small
\caption{Efficient \(p\)-value Computation for A-Hit}
\label{alg:ahit-efficient}
\begin{algorithmic}[1]
\REQUIRE
    \(\{\hat f(X_i)\}_{i=1}^{n+k}\);
    \(\{Y_i\}_{i=1}^{n}\);
    \(L_k\);
    \(c\);
    \(R\),
    \(\delta\);
    \(T_k\).
\ENSURE \(\hat p_{k}^{\uparrow}\).

\IF{\(L_k>c-1\)}
    \STATE \textbf{return}
        \(\hat p_{k}^{\uparrow}:=\delta\).
\ENDIF

\STATE Set \(y_i^\uparrow:=Y_i\) for \(i=1,\ldots,n\)
    and \(y_i^\uparrow:=0\) for \(i=n+1,\ldots,n+k\).

\STATE Set \(y_i^\uparrow:=1\) for the
    \(L_k\) candidate observations with the
    smallest prediction scores, with ties broken as above.

\STATE Draw
    \(A^{(1)},\ldots,A^{(R)}
    \stackrel{\mathrm{i.i.d.}}{\sim}
    \Unif(\mathcal A_k)\).

\STATE Compute \(p_{k}^{\star}(y^\uparrow)\)
    using \eqref{eq:extension-oracle-pvalue}
    with \(Y_i=y_i^\uparrow\), \(i=1,\ldots,n+k\).

\STATE \textbf{return}
    \(\hat p_{k}^{\uparrow}
    :=\delta+p_{k}^{\star}(y^\uparrow)\).
\end{algorithmic}
\end{algorithm}

\section{B-Hit: Batch Hit Count Inference}
\label{sec:fixed-batch}

In this section, we introduce the B-Hit procedure
and its theoretical guarantees.
We first describe how B-Hit uses conformal \(p\)-values for
the null hypotheses in \eqref{eq:bhit-hypotheses}
to identify the largest candidate hit count
for the candidate batch sequence of fixed length \(N\).
We then show how to exactly construct
these \(p\)-values.

\subsection{From Tests to Design}
\label{sec:fixed-batch-design}

To formulate the B-Hit procedure, we test each hypothesis
\(\calH_{0,c}\) in \eqref{eq:bhit-hypotheses} sequentially
using the corresponding conformal \(p\)-value \(p_c\in[0,1]\).
Each hypothesis tests whether a candidate batch sequence
of fixed length \(N\) contains at least \(c\) hits.
We require \(p_c\) to satisfy the following condition.

\begin{condition}[Conservativeness of $p_c$ for B-Hit]
\label{cond:fixed-batch-pvalues}
\label{cond:fixed-batch-conservativeness}
For every fixed \(c\in\{1,\ldots,N\}\) and \(\alpha\in[0,1]\),
\begin{equation}
    \PP\!\left(p_c\le\alpha,\;\calH_{0,c}\right)\le\alpha.
    \label{eq:fixed-batch-general-validity}
\end{equation}
\end{condition}

In Section~\ref{sec:fixed-batch-oracle}, we construct an oracle
\(p\)-value \(p_{c}^{\star}\)
that requires the unobserved candidate responses \(Y\).
In Section~\ref{sec:fixed-batch-practical-pvalue}, we construct
a practical \(p\)-value \(\hat p_{c}\)
that can be computed without observing these responses.

We now describe how B-Hit uses the conformal
\(p\)-values \(p_c\), \(c\in\{1,\ldots,N\}\), sequentially to identify
\(\hat c\), the largest candidate hit count \(c\)
for which \(\calH_{0,c}\) is rejected.
To control the false rejection rate in
\eqref{eq:fixed-batch-objective} at level \(\alpha\),
we reject \(\calH_{0,c}\) if \(p_c\le \alpha/N\) at each candidate hit count \(c\).
The set of rejected candidate hit counts is therefore
\begin{equation}
    \mathcal R_{\alpha}
    :=
    \left\{
        c\in\{1,\ldots,N\}:
        p_c\le\frac{\alpha}{N}
    \right\}.
    \label{eq:fixed-batch-selection}
\end{equation}
We return
\(\hat c=\max\mathcal R_\alpha\) as defined in
Section~\ref{sec:background}.
The complete procedure is summarized in
Algorithm~\ref{alg:fixed-batch-overview}
in Appendix~\ref{app:bhit-procedure}. The following theorem establishes that B-Hit controls
the false rejection rate.
\begin{theorem}[B-Hit guarantee]
\label{thm:fixed-batch-main}
Suppose that \(p_c\) satisfies
Condition~\ref{cond:fixed-batch-conservativeness}
for every \(c\in\{1,\ldots,N\}\) with
\(\PP(\calH_{0,c})>0\).
For any \(\alpha\in(0,1)\), the output \(\hat c\) of
Algorithm~\ref{alg:fixed-batch-overview} satisfies the guarantee
in \eqref{eq:fixed-batch-objective}.
\end{theorem}

\subsection{Oracle \(p\)-value.}
\label{sec:fixed-batch-oracle}

We now construct an oracle conformal \(p\)-value
for testing \(\calH_{0,c}\) in \eqref{eq:bhit-hypotheses}.
To do so, we suppose that the candidate responses
\(Y_{n+1},\ldots,Y_{n+N}\) in \(\mathcal D_{\mathrm{test}}\)
are known.
In Section~\ref{sec:fixed-batch-practical-pvalue}, we use
this construction to obtain a practical \(p\)-value
when the candidate responses are unobserved.

For the test against \(\calH_{0,c}\),
let \(T_c(A)\) denote a feature-based,
permutation-invariant test statistic for a set \(A\) of
\(N\) observation indices, using the prediction
scores \(\{\hat f(X_i):i\in A\}\).
As in Section~\ref{sec:extension-oracle}, the candidate
positions are \(\mathcal I_N=\{n+1,\ldots,n+N\}\),
and the set of possible assignments to the candidate
positions is
\(\mathcal A_N=\{A\subseteq\{1,\ldots,n+N\}:|A|=N\}\).

For a prespecified integer \(R\ge1\), we draw
\(A^{(1)},\ldots,A^{(R)}
    \stackrel{\mathrm{i.i.d.}}{\sim}
    \Unif(\mathcal A_N)\).
For each subset \(A^{(r)}\), we compute
\(T_c(A^{(r)})\) and then compare it with
\(T_c(\mathcal I_N)\).

As in Section~\ref{sec:extension-oracle},
counting every sampled subset \(A^{(r)}\) satisfying
\(T_c(A^{(r)})\ge T_c(\mathcal I_N)\)
gives the naive conformal \(p\)-value
\(p_{c,\mathrm{naive}}:=
\frac{1}{R+1}
\Bigl[1+\sum_{r=1}^{R}
\one\!\left\{T_c(A^{(r)})\ge T_c(\mathcal I_N)\right\}
\Bigr]\).
To increase power, we exclude those subsets
containing at least \(c\) hits.
This gives the oracle conformal \(p\)-value
\begin{equation}
\begin{aligned}
    p_{c}^{\star}(Y)
    &:=
    \frac{1}{R+1}
    \Biggl[
        1+
        \sum_{r=1}^{R}
        \one\!\left\{
            \sum\nolimits_{i\in A^{(r)}}Y_i< c
        \right\}
    \\
    &\qquad\qquad\quad
        \times
        \one\!\left\{
            T_c(A^{(r)})\ge T_c(\mathcal I_N)
        \right\}
    \Biggr].
\end{aligned}
\label{eq:fixed-batch-oracle-pvalue}
\end{equation}
The following lemma establishes the conservativeness of
\(p_{c}^{\star}\) for each fixed \(c\).
\begin{lemma}[Oracle \(p\)-value conservativeness]
\label{lem:fixed-batch-oracle-validity}
For every fixed \(c\in\{1,\ldots,N\}\) and prespecified integer \(R\ge1\),
if the pooled observations \(\{(X_i,Y_i)\}_{i=1}^{n+N}\) are exchangeable,
then \(p_{c}^{\star}\) satisfies~\ref{cond:fixed-batch-conservativeness}.
\end{lemma}
As in Section~\ref{sec:extension-oracle},
for the same sampled subsets
\(A^{(1)},\ldots,A^{(R)}\), we have
\(p_c^\star(Y)\le p_{c,\mathrm{naive}}\).

\subsection{Practical \(p\)-value.}
\label{sec:fixed-batch-practical-pvalue}
\label{sec:fixed-batch-practical}
\label{sec:fixed-batch-feasibility}

The oracle \(p\)-value cannot be evaluated directly
because \(Y_{n+1},\ldots,Y_{n+N}\) are unobserved.
In this section, we discuss a practical procedure to
compute the conformal \(p\)-value.
Let \(y=(y_1,\ldots,y_{n+N})\in\{0,1\}^{n+N}\)
denote a candidate response realization of all \(n+N\)
pooled binary responses.
As discussed in Section~\ref{sec:extension-practical-pvalue},
maximizing \(p_{c}^{\star}(y)\) over all realizations
\(y\) that retain the observed calibration responses and
satisfy \(\calH_{0,c}\) can make the test overly conservative.
To address this issue, we restrict the maximization to
a feasible set \(F_c\subseteq\{0,1\}^{n+N}\)
satisfying the following condition.

\begin{definition}[Feasible-set coverage]
\label{def:fixed-batch-feasible-coverage}
For a fixed \(c\in\{1,\ldots,N\}\) and \(\delta\in[0,1)\),
a feasible set \(F_c\), constructed from the observed calibration data
\(\mathcal D_{\mathrm{cal}}\) and candidate features
\(\{X_{n+1},\ldots,X_{n+N}\}\), satisfies the coverage condition
at error level \(\delta\) if
\begin{equation}
    \PP\!\left(
        (Y_1,\ldots,Y_{n+N})\notin F_c,\;
        \calH_{0,c}
    \right)
    \le\delta.
    \label{eq:fixed-batch-feasible-coverage}
\end{equation}
\end{definition}
To preserve~\ref{cond:fixed-batch-conservativeness}, we define
the practical conformal \(p\)-value by maximizing \(p_{c}^{\star}(y)\)
over \(F_c\) and adding the prespecified error allowance \(\delta\in[0,1)\),
\begin{equation}
    \hat p_{c}
    :=\max_{y\in F_c}p_{c}^{\star}(y)+\delta,
    \qquad F_c\ne\varnothing.
    \label{eq:fixed-batch-practical-pvalue}
\end{equation}
The following theorem establishes that the practical
conformal \(p\)-value preserves conservativeness.
\begin{theorem}[Practical \(p\)-value conservativeness]
\label{thm:fixed-batch-practical-validity}
Under the exchangeability condition in
Lemma~\ref{lem:fixed-batch-oracle-validity},
suppose that \(F_c\) satisfies Definition~\ref{def:fixed-batch-feasible-coverage}.
Then, for every fixed \(c\in\{1,\ldots,N\}\) and prespecified integer
\(R\ge1\), \(\hat p_{c}\) satisfies
~\ref{cond:fixed-batch-conservativeness}.
\end{theorem}

We now construct \(F_c\) with the required coverage.
As in Section~\ref{sec:extension-practical-pvalue}, we construct a
lower bound on the unobserved candidate hit count and use this bound
to restrict the response realizations \(y\) in \(F_c\).

\paragraph{Calibration and candidate hit counts.}
The pooled sample contains \(n\) calibration observations and
\(N\) candidate observations. The calibration hit count
\(C=\sum_{i=1}^{n}Y_i\) is observed, while the candidate hit count
\(S_N=\sum_{j=1}^{N}Y_{n+j}\) is unobserved.
Let \([\mathcal Z_N]\) denote the unordered collection of the \(n+N\)
pooled observations. The following lemma gives the distribution of \(S_N\).

\begin{lemma}[Hypergeometric distribution of the candidate hit count]
\label{lem:fixed-batch-block-hypergeom}
Under the exchangeability condition in
Lemma~\ref{lem:fixed-batch-oracle-validity},
\begin{equation}
    S_N\mid[\mathcal Z_N]
    \sim\operatorname{Hypergeom}(n+N,\,C+S_N,\,N).
    \label{eq:fixed-batch-block-hypergeom}
\end{equation}
\end{lemma}

\paragraph{Lower bound on the candidate hit count.}
For a hypothetical candidate hit count \(s\in\{0,\ldots,N\}\),
the pooled sample would contain \(C+s\) hits.
Let \(X_N(s)\) count how many of these hits are in the
\(N\) candidate positions. Then
\begin{equation}
    X_N(s)\sim\operatorname{Hypergeom}(n+N,\,C+s,\,N).
    \label{eq:fixed-batch-hypergeom}
\end{equation}
We exclude \(s\) if its lower-tail probability
\(\PP(X_N(s)\le s)\) is at most \(\delta\).
The lower bound \(L_N\) on the unobserved candidate hit count
is the smallest \(s\) that is not excluded:
\begin{equation}
    L_N:=
    \min\left\{
        s\in\{0,\ldots,N\}:
        \PP\!\left(X_N(s)\le s\right)>\delta
    \right\}.
    \label{eq:fixed-batch-lower-bound}
\end{equation}
By definition, \(S_N<L_N\) can occur only if \(S_N\) is excluded.
This gives the following coverage guarantee.

\begin{corollary}[Lower-bound coverage]
\label{cor:fixed-batch-block-coverage}
Under the conditions of Lemma~\ref{lem:fixed-batch-block-hypergeom},
\begin{equation}
    \PP(S_N<L_N)
    \le\delta.
    \label{eq:fixed-batch-block-coverage}
\end{equation}
\end{corollary}

\paragraph{Feasible set construction.}
Since the batch size \(N\) is fixed, we use the same lower bound
\(L_N\) for every \(c\in\{1,\ldots,N\}\).
For each \(c\), we define the feasible set
\begin{equation}
\begin{aligned}
    F_c:=\Bigl\{y\in\{0,1\}^{n+N}:\;&
        y_i=Y_i,\quad i=1,\ldots,n,\\
    &   S_N(y)\ge L_N,\quad S_N(y)<c\Bigr\}.
\end{aligned}
\label{eq:fixed-batch-feasible-set}
\end{equation}

\subsection{Computational Efficiency}
\label{sec:fixed-batch-computation}

The practical \(p\)-value in \eqref{eq:fixed-batch-practical-pvalue}
requires maximizing \(p_{c}^{\star}(y)\) over \(F_c\).
We avoid searching this set by constructing a single
response realization \(y^\uparrow\) that preserves conservativeness.

When \(F_c\ne\varnothing\), keep the calibration responses unchanged by
setting \(y_i^\uparrow=Y_i\) for \(i=1,\ldots,n\).
Assign binary response \(1\) to the \(L_N\) candidate observations
with the smallest prediction scores \(\hat f(X_i)\), using the same
tie-breaking convention as in Section~\ref{sec:extension-computation}.
Assign response \(0\) to all remaining candidate observations. Thus, $\sum_{j=1}^{N}y_{n+j}^\uparrow=L_N.$
Since \(F_c\ne\varnothing\) implies \(L_N\le c-1\), this realization
also satisfies the null constraint. These conditions give \(y^\uparrow\in F_c\).

We therefore define the computationally efficient alternative to
\eqref{eq:fixed-batch-practical-pvalue} by
\begin{equation}
    \hat p_{c}^{\uparrow}
    :=p_{c}^{\star}(y^\uparrow)+\delta,
    \qquad F_c\ne\varnothing.
    \label{eq:fixed-batch-efficient-pvalue}
\end{equation}
We set \(\hat p_{c}=\hat p_{c}^{\uparrow}=\delta\) when \(F_c=\varnothing\).
Otherwise, \(p_{c}^{\star}(y^\uparrow)\) can be evaluated directly
as described in Section~\ref{sec:fixed-batch-oracle},
using only \(y^\uparrow\). Given the score ordering and the lower bound \(L_N\),
we construct the candidate responses once at a cost
of \(O(N)\) and use the same \(y^\uparrow\) for every
\(c\) with \(F_c\ne\varnothing\).
When one evaluation of \(T_c\) costs \(O(N)\),
both \(\hat p_c^\uparrow\) and the naive \(p\)-value
\(p_{c,\mathrm{naive}}\) can be evaluated in
\(O(RN)\) time for each such \(c\).
The total cost of evaluating \(\hat p_c^\uparrow\)
over \(c=1,\ldots,N\) is therefore \(O(RN^2)\),
without enumerating \(F_c\).

Appendix~\ref{app:bhit-efficient-computation} gives the conservativeness
guarantee and the algorithm for computing \(\hat p_{c}^{\uparrow}\).

\section{Simulation Studies}
\label{sec:simulations}

\begin{figure*}[t]
    \centering
    \graphicspath{{icml/}{./}}
    \includegraphics[width=0.65\textwidth]{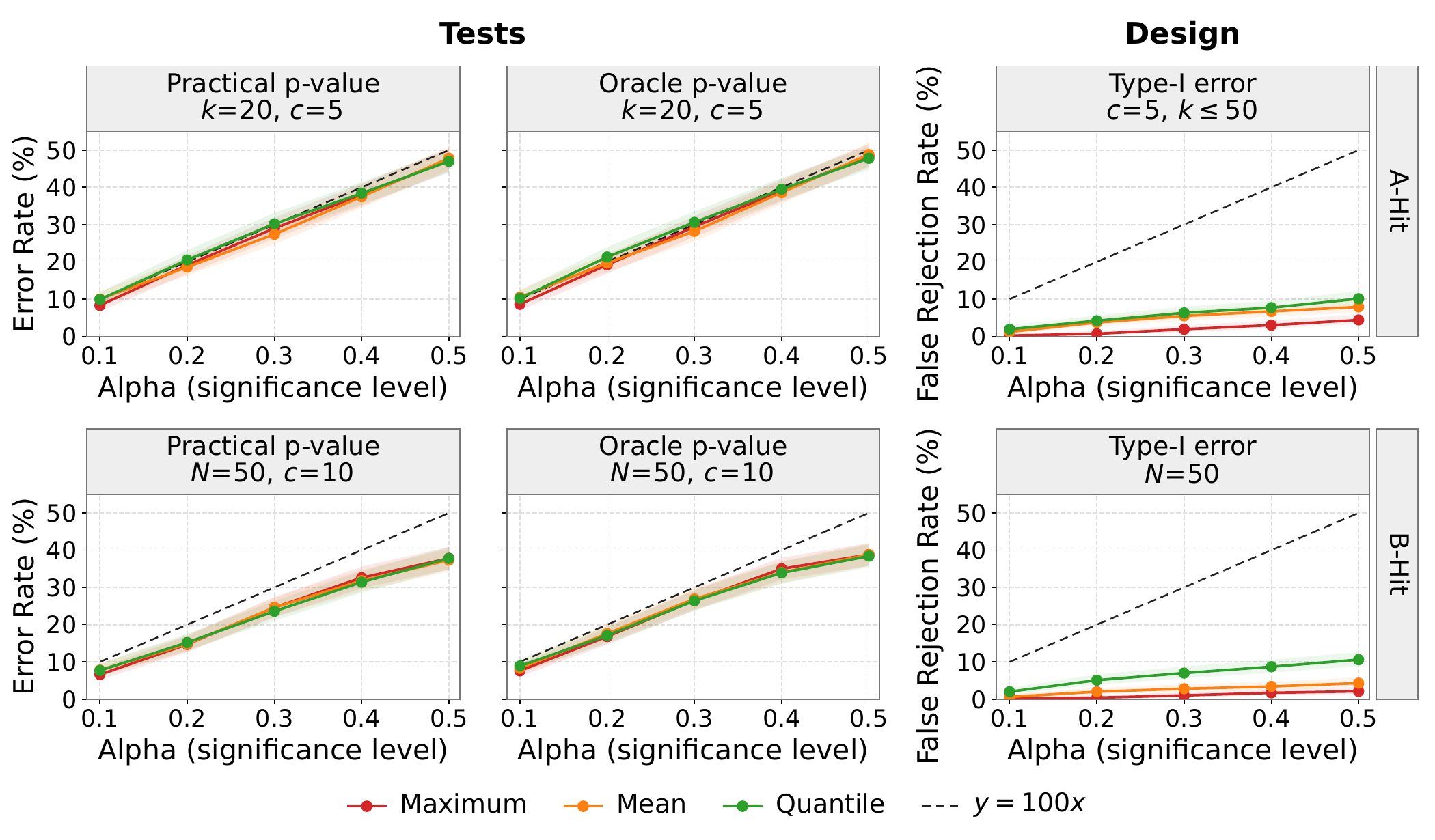}
    \caption{
    Empirical error rates for A-Hit (top) and B-Hit
    (bottom) at $q=0.2$ over $1{,}000$ repetitions.
    Maximum, Mean, and Quantile use the largest,
    average, and $c$th largest prediction scores,
    respectively.
    The first two columns show the conservativeness of the practical
    (left) and oracle (middle) $p$-value.
    The last column shows how often A-Hit stops with
    fewer than five hits among the candidates added
    so far (top) and how often B-Hit reports more hits
    than the batch contains (bottom).
    }
    \label{fig:validity}
\end{figure*}

We use simulated data to evaluate the validity and power
of A-Hit and B-Hit.
We first examine whether the practical and oracle tests,
as well as both design procedures, control the error rate
at the chosen level $\alpha$.
We then study how many candidates A-Hit needs to reach
a given target and how many hits B-Hit reports in a
fixed-size batch.

\subsection{Simulation Setup}
\label{sec:simulation-setup}

We generate feature vectors $X\sim\mathcal N_{10}(0,I_{10})$.
Following \citet{friedman2001greedy}, we construct a nonlinear
function $F^\star$ as a weighted sum of $20$ Gaussian
functions, each depending on a randomly selected subset
of the ten features.
We draw $F^\star$ once and keep it fixed across all repetitions.
We then generate $Y\mid X\sim\mathrm{Bernoulli}(\pi(X))$,
where $\pi(X)$ is a logistic function of $F^\star(X)$.
For each target hit rate $q$, we choose $\pi$ so that
$\PP(Y=1)\approx q$.
The expected number of hits among $N$ candidates is
therefore $m=Nq$.

For each setting, we run $1{,}000$ independent repetitions.
In each repetition, we generate new data and fit a ridge
logistic regression model \citep{lecessie1992ridge} $\hat f$ on $n_0=2{,}000$
observations.
We use $n=1{,}000$ additional labeled observations for
calibration and evaluate both procedures on the same
sequence of $N=50$ candidates.
A-Hit adds candidates in the order in which they are
generated.
Appendix~\ref{app:simulation-details} describes the data
generation process.

\subsection{Simulation Results}
\label{sec:simulation-results}

Figure~\ref{fig:validity} shows that the practical and
oracle tests give similar error rates for all three
test statistics, differing by at most $2.8$ percentage
points.
For both A-Hit and B-Hit, the false rejection rates
stay below the nominal level $\alpha$ across all
settings.
Among the three test statistics, Maximum gives the
lowest false rejection rate for both procedures at
every level.
At $\alpha=0.5$, A-Hit stops too early in $4.4\%$
of runs and B-Hit overestimates the number of hits
in $2.1\%$ of runs.
We use Maximum in the remaining experiments and set $R=9{,}999$
and $\delta=0.0005$.

\begin{figure*}[t]
    \centering
    \graphicspath{{icml/}{./}}

    \begin{minipage}[t]{0.49\textwidth}
        \centering
        \includegraphics[width=\linewidth]{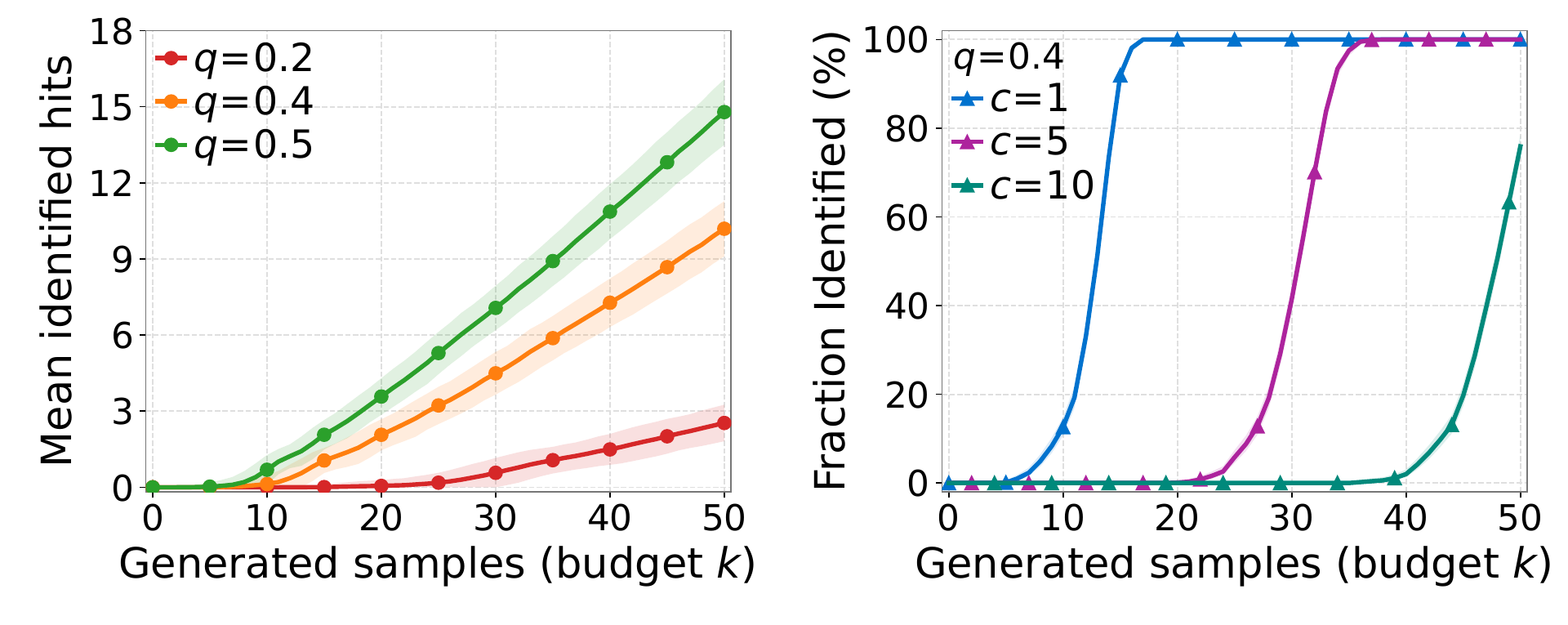}\par
        \makebox[0.5\linewidth]{\small (a)}%
        \makebox[0.5\linewidth]{\small (b)}
    \end{minipage}\hfill
    \begin{minipage}[t]{0.49\textwidth}
        \centering
        \includegraphics[width=\linewidth]{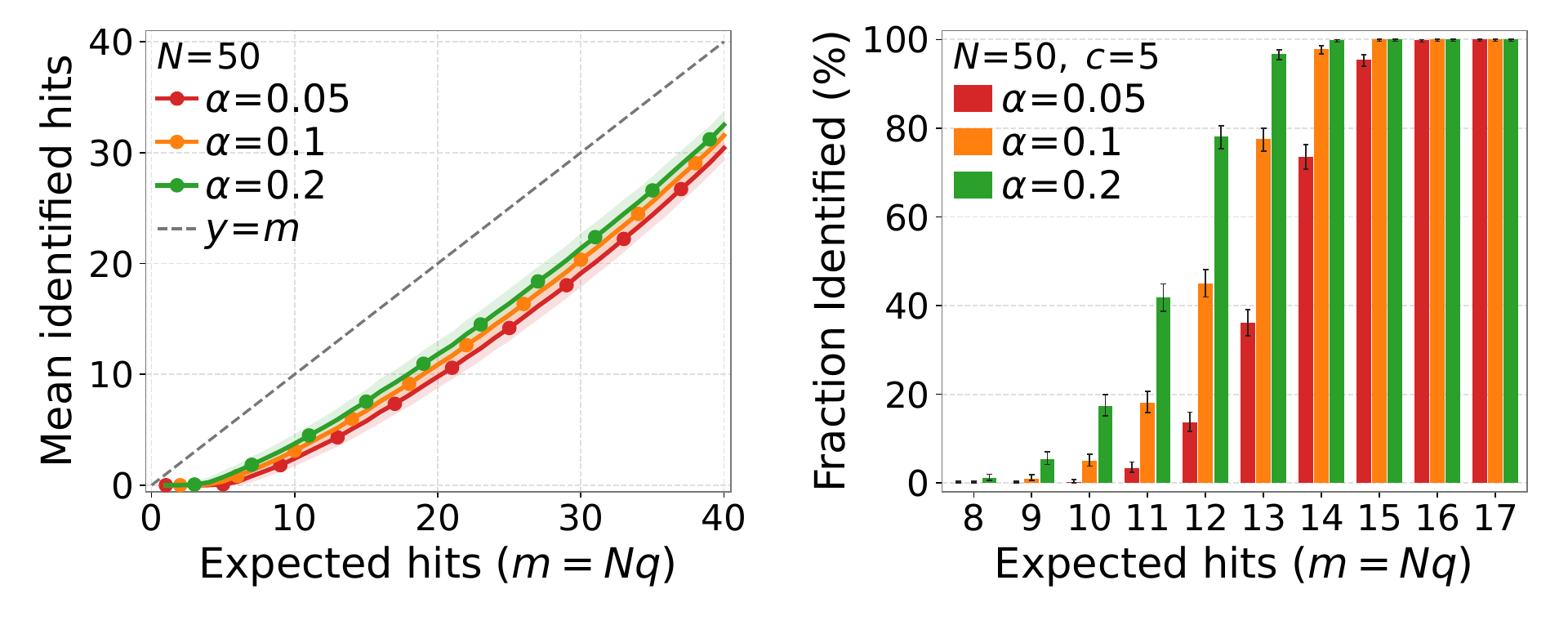}\par
        \makebox[0.5\linewidth]{\small (c)}%
        \makebox[0.5\linewidth]{\small (d)}
    \end{minipage}

    \caption{
    Performance of A-Hit and B-Hit.
    \textbf{(a), (b) A-Hit.}
    A-Hit reaches target $c$ by budget $k$ if it
    stops after adding at most $k$ candidates.
    (a) For each hit rate $q$, we plot the largest
    target reached by budget $k$, averaged over
    repetitions.
    (b) At $q=0.4$, we plot the percentage of runs
    in which A-Hit reaches each target
    $c\in\{1,5,10\}$ by budget $k$.
    \textbf{(c), (d) B-Hit.}
    We vary the expected number of hits $m=Nq$
    at three significance levels $\alpha$.
    (c) We plot the mean reported count $\hat c$
    against $m$ for $m=1,\ldots,40$.
    (d) For each $m=8,\ldots,17$, bars show the
    percentage of runs in which B-Hit reports
    at least five hits ($\hat c\geq5$).
    }
    \label{fig:performance}
\end{figure*}

Figure~\ref{fig:performance}(a) shows the average number of hits that A-Hit
reports as the candidate budget
$k$ increases at all three hit rates.
At $q=0.2$, the mean reported hit count increases slowly
from $0.57$ at $k=30$ to $2.54$ at $k=50$.
At $q=0.4$, it increases from $4.49$ to $10.19$
over the same range.
At $q=0.5$, the increase is even larger, from
$7.07$ to $14.79$.
At the full budget of $50$ candidates, these counts
correspond to approximately $25\%$, $51\%$, and
$59\%$ of the number of hits contained in the candidate sequence, respectively.

For each $c\in\{1,5,10\}$, A-Hit stops adding
candidates as soon as there is sufficient evidence
that the sequence contains at least $c$ hits.
Figure~\ref{fig:performance}(b) shows the percentage
of runs in which A-Hit stops after adding at most
$k$ candidates at $q=0.4$.
As $c$ increases, A-Hit requires more candidates
to reach this conclusion.
For $c=1$, A-Hit stops within the first $10$
candidates in $12.6\%$ of runs and within the first
$17$ candidates in all runs.
For $c=5$, this percentage increases sharply from
$41.4\%$ at $k=30$ to $97.5\%$ at $k=35$ and
reaches $100\%$ at $k=38$.
For $c=10$, A-Hit stops within the first $40$
candidates in only $2\%$ of runs.
With ten additional candidates, this percentage
increases to $75.9\%$.

Figure~\ref{fig:performance}(c) shows that the number of hits B-Hit
reports as the expected number of hits
in the batch sequence increases from $1$ to $40$.
All three curves increase slowly at first and then
grow approximately linearly with $m$.
At $\alpha=0.05$, B-Hit reports $2.41$ hits on
average at $m=10$, $9.79$ at $m=20$, and $30.41$
at $m=40$.
At $\alpha=0.1$, the mean reported count follows
a similar trend and reaches $31.55$ at $m=40$.
At $\alpha=0.2$, B-Hit gives the largest mean
reported count, reaching $32.50$ at $m=40$.

Figure~\ref{fig:performance}(d) shows how often
B-Hit concludes that a batch of $N=50$ candidates
contains at least five hits as the expected number
of hits $m$ increases.
For each $m$ and $\alpha$, we record the percentage
of the $1{,}000$ runs in which B-Hit reports
$\hat c\geq5$.
At $\alpha=0.05$, this percentage increases from
$13.7\%$ at $m=12$ to $99.9\%$ at $m=16$.
At $\alpha=0.1$, it reaches $97.9\%$ at $m=14$
and $100\%$ at $m=15$.
At $\alpha=0.2$, it reaches $96.8\%$ at $m=13$
and $99.9\%$ at $m=14$.

\section{Real Data Application}
\label{sec:additional-data-experiments}

\subsection{Datasets}
\label{sec:belka-data}

We apply A-Hit and B-Hit to the Big Encoded Library for
Chemical Assessment (BELKA) from the NeurIPS 2024 Kaggle
competition \citep{blevins2024belka}.
The goal of the competition was to predict whether a small
molecule binds to a given protein.
We use the labeled training data, which give the binding
results of $98{,}415{,}610$ molecules for each of three
proteins. The same molecules were screened against
bromodomain-containing protein 4 (BRD4), human serum
albumin (HSA), and soluble epoxide hydrolase (sEH).

We treat each protein as a separate screening problem.
For a given protein, each observation $(X_i,Y_i)$ corresponds
to one molecule.
The field \texttt{molecule\_smiles} gives its chemical
structure as a SMILES string.
We use RDKit \citep{rdkit2026} to convert this string into
a $2{,}048$-bit Morgan fingerprint $X_i$ of radius two
\citep{rogers2010extended}.
We take $Y_i$ directly from the field \texttt{binds}.
A molecule is a hit for the protein if $\texttt{binds}=1$
and a non-hit if $\texttt{binds}=0$.

Table~\ref{tab:belka-data} gives the number of hits and
the hit rate for each protein.
The hit rates range from $0.415\%$ for HSA to $0.736\%$
for sEH.
Thus, a random sample of $10{,}000$ molecules contains
about $41.5$ hits for HSA and $73.6$ for sEH on average.

\begingroup
\setlength{\intextsep}{6pt}
\begin{table}[H]
\centering
\captionsetup{
    position=above,
    format=plain,
    justification=raggedright,
    singlelinecheck=false,
    font=normalsize,
    labelfont=normalfont,
    textfont=normalfont,
    labelsep=colon,
    skip=2pt
}
\caption{Sample sizes, hit counts, and hit rates in the
labeled BELKA data.}
\label{tab:belka-data}
\scriptsize
\setlength{\tabcolsep}{1pt}
\renewcommand{\arraystretch}{1.15}
\begin{tabular*}{\columnwidth}{@{\extracolsep{\fill}}lccc@{}}
\toprule
\textbf{Protein}
& \textbf{Sample size}
& \textbf{Hits}
& \textbf{Hit rate} \\
\midrule
BRD4 & 98,415,610 & 456,964 & 0.464\% \\
HSA  & 98,415,610 & 408,410 & 0.415\% \\
sEH  & 98,415,610 & 724,532 & 0.736\% \\
\bottomrule
\end{tabular*}
\end{table}
\endgroup

\subsection{Results}
\label{sec:belka-results}

We fit a separate ridge logistic regression model $\hat f$
for each protein using the same random sample of
$n_0=10{,}000{,}000$ molecules.
We use the same loss function and regularization parameter
$\lambda_{\mathrm{reg}}=0.001$ as in the simulations
described in Appendix~\ref{app:synthetic-data}.
We keep the three fitted models fixed throughout
$10{,}000$ repetitions.
In each repetition, we draw $110{,}000$ molecules without
replacement from the remaining $88{,}415{,}610$.
We take the first $10{,}000$ as candidates in the order
drawn and use the other $n=100{,}000$ for calibration.
We use the same molecules in the same order for all three
proteins.
Samples are drawn independently across repetitions and
may overlap.

For each protein, we add independent $\Unif([0,10^{-10}])$
noise to the predicted binding probabilities to break ties.
A-Hit and B-Hit share the same scores and calibration data.
We use the candidate labels only for evaluation.
Both procedures use the maximum prediction score as the
test statistic.
We set $\alpha=0.05$ and use the $p$-values in
\eqref{eq:extension-efficient-pvalue} and
\eqref{eq:fixed-batch-efficient-pvalue} with
$R=999{,}999$ and $\delta=10^{-6}$.

\paragraph{A-Hit.}
We consider four target hit counts $c\in\{1,5,10,20\}$.
For each target $c$, we sequentially add molecules
until we have sufficient evidence that the sequence
contains at least $c$ hits or reach the maximum
budget of $N=10{,}000$ molecules.
At each $k=c,\ldots,N$, we test $\calH_{0,k}=\{S_k<c\}$
at level $\alpha/(N-c+1)$ and stop at the first rejection.
If no test rejects, we set $\hat k=0$ and use the full
budget when computing the mean sequence length.

\begin{figure*}[t]
\centering
\graphicspath{{icml/}{./}{jasa/}{figures/}}

\begin{subfigure}[t]{0.5\textwidth}
    \centering
    \includegraphics[
        width=\linewidth,
        height=0.48\textheight,
        keepaspectratio
    ]{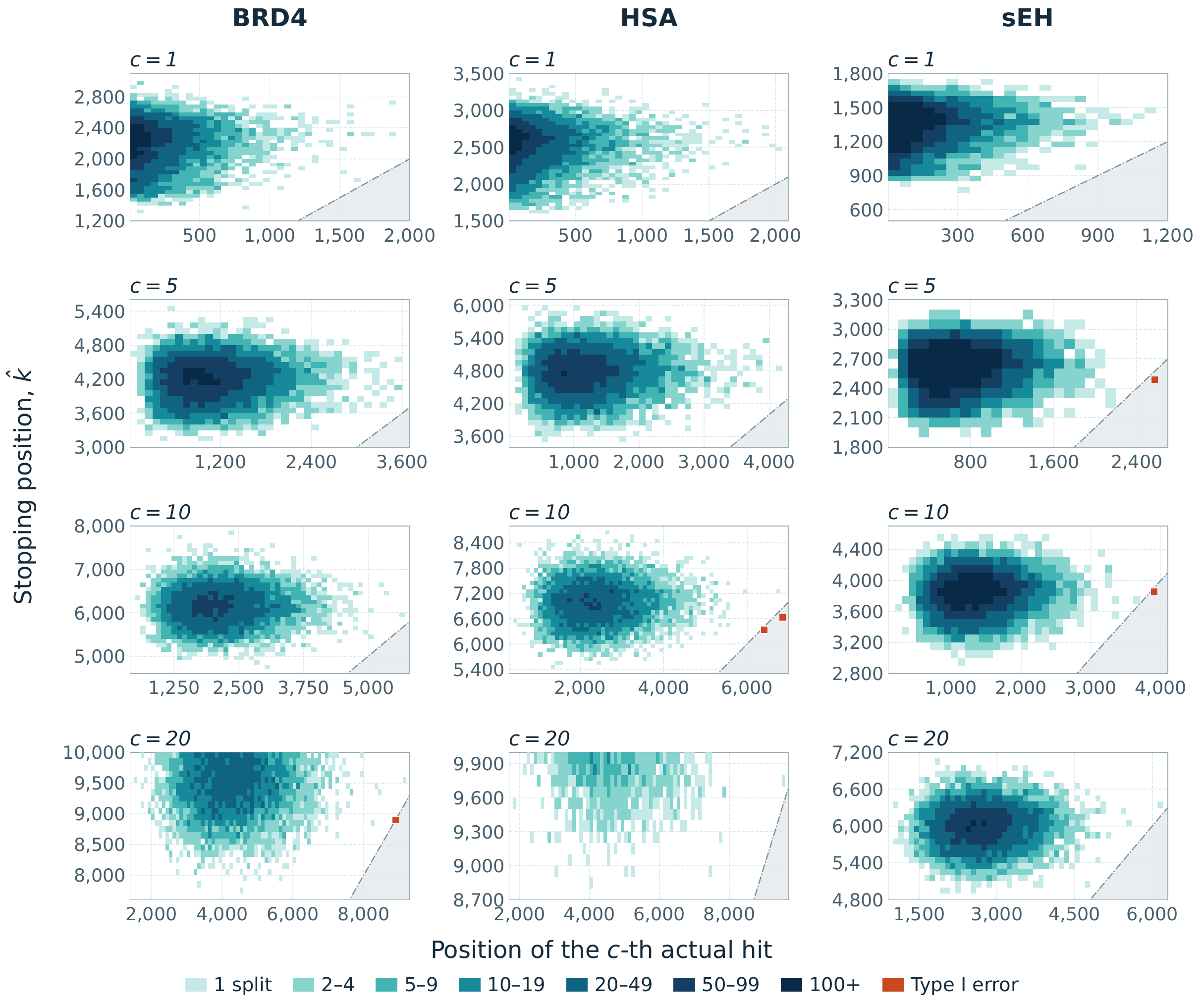}
    \caption{A-Hit}
    \label{fig:belka-a}
\end{subfigure}\hfill
\begin{subfigure}[t]{0.5\textwidth}
    \centering
    \includegraphics[
        width=\linewidth,
        height=0.48\textheight,
        keepaspectratio
    ]{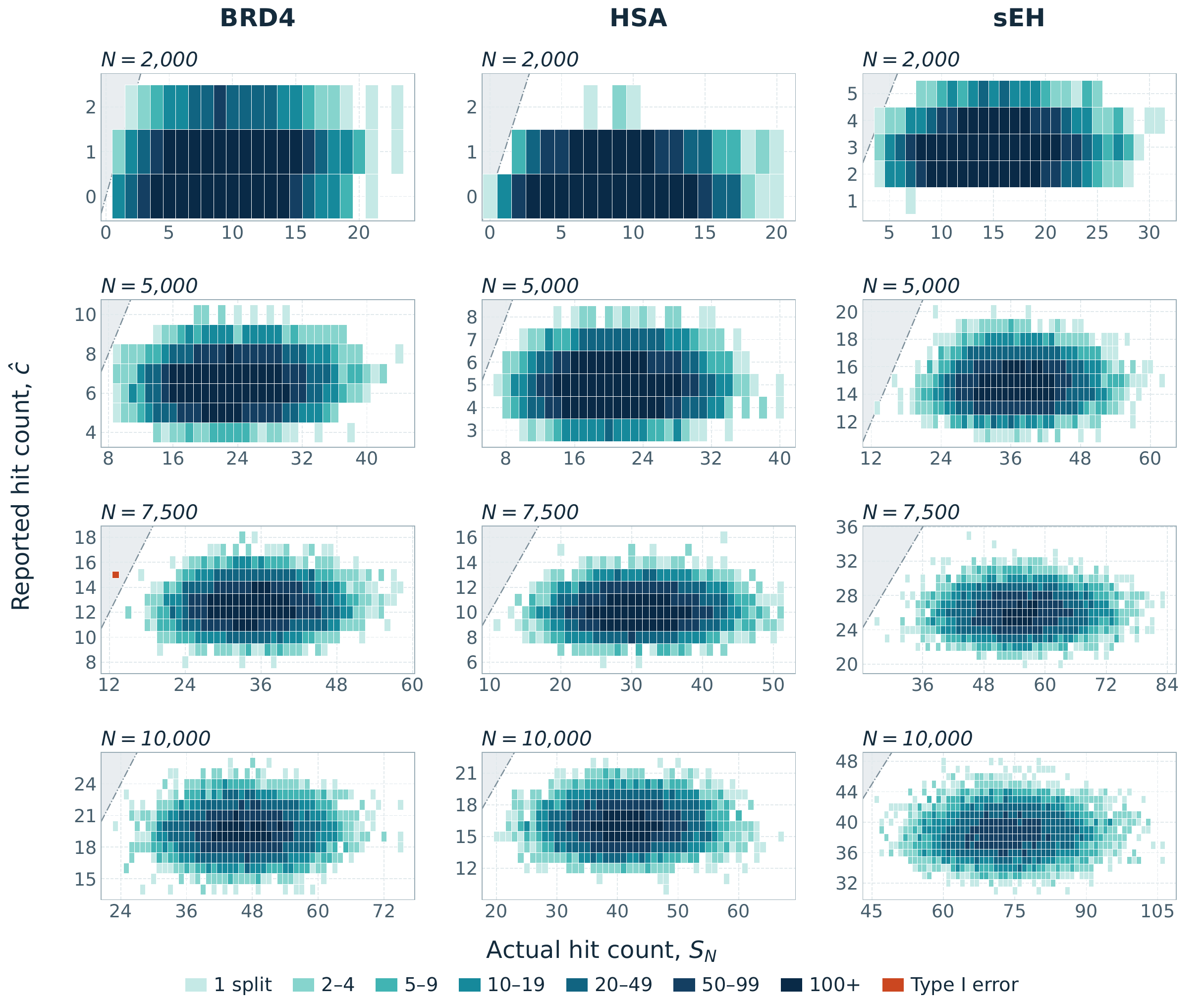}
    \caption{B-Hit}
    \label{fig:belka-b}
\end{subfigure}

\caption{
BELKA results at $\alpha=0.05$.
(a) Stopping position versus the position of the $c$-th
hit when A-Hit stops.
Cells span $50$ positions per axis for $c=1$ and $100$
otherwise.
(b) Reported versus actual hit counts for all repetitions.
Darker cells indicate more repetitions.
Red squares mark Type~I errors.
Axis ranges vary.
}
\label{fig:belka}
\end{figure*}

Figure~\ref{fig:belka}(a) plots the stopping position
$\hat k$ determined by A-Hit against the actual position
of the $c$-th hit.
The three columns correspond to BRD4, HSA, and sEH,
from left to right.
The four rows correspond to target hit counts
$c=1,5,10,20$, from top to bottom.
For each protein and target $c$, the horizontal axis
shows how many molecules are needed to obtain $c$
actual hits.
The vertical axis shows how many molecules A-Hit
includes before stopping.

Among the $10{,}000$ repetitions, we plot only those
in which A-Hit stops within the budget of $10{,}000$
molecules.
For example, for sEH with $c=5$, the fifth hit appears
between positions $601$ and $700$ and A-Hit stops
between positions $2{,}501$ and $2{,}600$ in $237$
repetitions.
The corresponding cell is shown in the darkest blue,
which represents at least $100$ repetitions.

The dashed line represents the case where A-Hit stops
exactly when the $c$-th hit enters the sequence.
Above the line, A-Hit continues to add molecules
even though the sequence already contains at least
$c$ hits.
The gray region below the line corresponds to a
Type~I error, where A-Hit stops before the actual $c$-th hit
enters the sequence, i.e., $S_{\hat k}<c$.
Each red square marks such an error.

For sEH with $c=5$, A-Hit stops in every repetition.
The fifth hit appears at position $679$ on average,
whereas the mean stopping position is $2{,}614$.
The single red square in this panel marks a stop at
position $2{,}488$ with only four hits.
The fifth hit appears at position $2{,}574$.
As the target increases, A-Hit generally stops later.
For HSA, all $10{,}000$ sequences contain at least $20$
hits, but A-Hit stops for $c=20$ in only $772$ repetitions.
Of these, $659$ stops occur after position $9{,}500$.

\paragraph{B-Hit.}
We now fix the batch sequence size and ask how many hits we can
report.
For each protein, we take the first $N$ molecules from
the same sequence, with
$N\in\{2{,}000,5{,}000,7{,}500,10{,}000\}$.
For $c=1,\ldots,N$, we test $\calH_{0,c}=\{S_N<c\}$
at level $\alpha/N$.
We report the largest $c$ for which we reject $\calH_{0,c}$,
or $\hat c=0$ if no test rejects.
We include these zero reports when computing the mean.

Figure~\ref{fig:belka}(b) plots the reported hit count
$\hat c$ against the actual hit count $S_N$ across
all $10{,}000$ repetitions.
The three columns correspond to BRD4, HSA, and sEH,
from left to right.
The four rows correspond to batch sizes
$N=2{,}000,5{,}000,7{,}500,10{,}000$, from top to bottom.
For each protein and batch size $N$, the horizontal
axis shows the actual number of hits in the batch,
and the vertical axis shows the number of hits
reported by B-Hit.
The color of each cell shows how often B-Hit reports
$\hat c$ hits in a batch containing $S_N$ actual hits.
Darker cells indicate more frequent outcomes.
For example, for HSA at $N=10{,}000$, the cell at
$(41,16)$ represents the $186$ repetitions in which
the batch contains $41$ hits and B-Hit reports $16$.
On the dashed line, B-Hit reports exactly the actual
number of hits in the batch.
Below the line, B-Hit reports fewer hits than the
batch contains.
The gray region above the line corresponds to a
Type~I error, where B-Hit overestimates the actual
number of hits in the batch, i.e., $\hat c>S_N$.
Each red square marks such an error.
The only red square occurs for BRD4 at $N=7{,}500$,
where B-Hit reports $15$ hits in a batch that
contains only $13$.

For HSA at $N=10{,}000$, the actual count ranges from
$20$ to $67$.
The dark horizontal band shows that the reported count
varies much less.
B-Hit reports between $14$ and $18$ hits in $8{,}802$
repetitions.
In the $9{,}228$ repetitions in which A-Hit does not
reach the target of $20$ hits, B-Hit reports between
$10$ and $19$ hits in each corresponding batch.

For all three proteins, B-Hit reports fewer hits on
average in smaller batches.
For BRD4 at $N=2{,}000$, every batch contains at least
one hit, but B-Hit reports zero in $5{,}257$ repetitions.
In these cases, the evidence is too weak to conclude
that the batch contains even one hit.

Tables~\ref{tab:belka-ahit} and~\ref{tab:belka-bhit}
use all $10{,}000$ repetitions for each setting.
For $c=20$, A-Hit stops in $76.54\%$ of repetitions for
BRD4, $7.72\%$ for HSA, and $100\%$ for sEH.
At $N=10{,}000$, B-Hit reports $19.57$, $16.17$, and
$38.66$ hits on average, respectively.
The false rejection rate is the percentage of all
repetitions with a Type~I error.
It never exceeds $0.02\%$ for A-Hit or $0.01\%$ for B-Hit.

\begingroup
\setlength{\intextsep}{6pt}
\begin{table}[H]
\centering
\captionsetup{
    position=above,
    format=plain,
    justification=raggedright,
    singlelinecheck=false,
    font=normalsize,
    labelfont=normalfont,
    textfont=normalfont,
    labelsep=colon,
    skip=2pt
}
\caption{A-Hit results on BELKA with a budget of $10{,}000$
molecules at $\alpha=0.05$.}
\label{tab:belka-ahit}
\scriptsize
\setlength{\tabcolsep}{1pt}
\renewcommand{\arraystretch}{1.15}
\begin{tabular*}{\columnwidth}{@{\extracolsep{\fill}}lcccc@{}}
\toprule
 & & \multicolumn{3}{c}{$\alpha=0.05$} \\
\cmidrule(l){3-5}
Protein
& \shortstack{Target hit\\count $c$}
& \shortstack{Mean\\length}
& \shortstack{Stopping\\rate (\%)}
& \shortstack{Type I\\error (\%)} \\
\midrule

BRD4 & 1  & 2,187.48 & 100.00 & 0.00 \\
     & 5  & 4,191.42 & 100.00 & 0.00 \\
     & 10 & 6,155.09 & 100.00 & 0.00 \\
     & 20 & 9,547.23 & 76.54  & 0.01 \\
\addlinespace

HSA  & 1  & 2,534.35 & 100.00 & 0.00 \\
     & 5  & 4,771.71 & 100.00 & 0.00 \\
     & 10 & 6,976.11 & 100.00 & 0.02 \\
     & 20 & 9,980.01 & 7.72   & 0.00 \\
\addlinespace

sEH  & 1  & 1,345.16 & 100.00 & 0.00 \\
     & 5  & 2,614.32 & 100.00 & 0.01 \\
     & 10 & 3,838.98 & 100.00 & 0.01 \\
     & 20 & 5,993.24 & 100.00 & 0.00 \\

\bottomrule
\end{tabular*}
\end{table}
\endgroup

\begingroup
\setlength{\intextsep}{6pt}
\begin{table}[H]
\centering
\captionsetup{
    position=above,
    format=plain,
    justification=raggedright,
    singlelinecheck=false,
    font=normalsize,
    labelfont=normalfont,
    textfont=normalfont,
    labelsep=colon,
    skip=2pt
}
\caption{B-Hit results on BELKA by batch size at
$\alpha=0.05$.}
\label{tab:belka-bhit}
\scriptsize
\setlength{\tabcolsep}{1pt}
\renewcommand{\arraystretch}{1.15}
\begin{tabular*}{\columnwidth}{@{\extracolsep{\fill}}lcccc@{}}
\toprule
 & & \multicolumn{3}{c}{$\alpha=0.05$} \\
\cmidrule(l){3-5}
Protein
& \shortstack{Batch\\size $N$}
& \shortstack{Mean actual\\count}
& \shortstack{Mean reported\\count}
& \shortstack{Type I\\error (\%)} \\
\midrule

BRD4 & 2,000  & 9.26  & 0.51  & 0.00 \\
     & 5,000  & 23.24 & 6.44  & 0.00 \\
     & 7,500  & 34.85 & 12.59 & 0.01 \\
     & 10,000 & 46.43 & 19.57 & 0.00 \\
\addlinespace

HSA  & 2,000  & 8.32  & 0.14  & 0.00 \\
     & 5,000  & 20.78 & 4.96  & 0.00 \\
     & 7,500  & 31.11 & 10.18 & 0.00 \\
     & 10,000 & 41.52 & 16.17 & 0.00 \\
\addlinespace

sEH  & 2,000  & 14.67 & 2.90  & 0.00 \\
     & 5,000  & 36.79 & 14.74 & 0.00 \\
     & 7,500  & 55.22 & 26.14 & 0.00 \\
     & 10,000 & 73.64 & 38.66 & 0.00 \\

\bottomrule
\end{tabular*}
\end{table}
\endgroup

\section{Conclusion}
\label{sec:conclusion}

We show how to use conformal tests to plan an experiment
before observing the candidate outcomes.
Given a target number of hits, A-Hit stops adding candidates
to the sequence as soon as the data provide sufficient
evidence that the target has been met.
For a fixed batch, B-Hit reports the largest integer \(c\)
for which the data support a claim of at least \(c\) hits.
Under exchangeability, each procedure controls the probability
of overstating the number of hits in finite samples.
In our simulations, empirical error rates were often well
below the nominal level.
An open question is whether exploiting the nesting of the
hypotheses can help A-Hit stop earlier and B-Hit report
more hits while preserving these guarantees.

\section*{Impact Statement}
In molecular screening, these procedures may help researchers
decide how many compounds to assay and whether a batch
warrants further study.
If B-Hit reports zero, the evidence is insufficient to
conclude that the batch contains even one hit.
Discarding the batch on this basis alone could lead
researchers to overlook promising compounds.
The guarantees also depend on how candidates are selected.
For example, retaining only the highest-scoring compounds
can violate exchangeability with an unselected calibration
sample.
Identifying individual hits still requires experimental
validation.

\newpage
\IfFileExists{icml/icml2026.bst}
  {\bibliographystyle{icml/icml2026}}
  {\bibliographystyle{icml2026}}

% Use the existing BibTeX database in the project.
\IfFileExists{icml/ref.bib}{\bibliography{icml/ref}}{%
\IfFileExists{ref.bib}{\bibliography{ref}}{%
\IfFileExists{icml/references.bib}{\bibliography{icml/references}}{%
\IfFileExists{icml/reference.bib}{\bibliography{icml/reference}}{%
\IfFileExists{reference.bib}{\bibliography{reference}}{%
\IfFileExists{references.bib}{\bibliography{references}}{%
\IfFileExists{icml/reference_checked.bib}{\bibliography{icml/reference_checked}}{%
\bibliography{reference_checked}}}}}}}}

\clearpage
\appendix
\onecolumn

\section{Randomized Tie-Breaking for Conformal \(p\)-Values}
\label{app:pvalue-tie-breaking}

We introduce a random variable \(U\sim\Unif[0,1]\)
to break ties in the oracle \(p\)-values in
\eqref{eq:extension-oracle-pvalue} and \eqref{eq:fixed-batch-oracle-pvalue}.
These variables are independent of the data and the subsets
\(A^{(1)},\ldots,A^{(R)}\).

\subsection{A-Hit}
\label{app:ahit-pvalue-tie-breaking}

For each fixed \(k\in\{c,\ldots,N\}\), the oracle \(p\)-value
with randomized tie-breaking is
\begin{equation}
\begin{aligned}
    p_{k}^{\star}(y)
    :=\frac{1}{R+1}\Biggl[
    U &+ \sum_{r=1}^{R}
        \one\!\left\{\sum_{i\in A^{(r)}}y_i< c\right\} \\
    &\quad\times\Bigl(
        \one\!\left\{T_k(A^{(r)})>T_k(\mathcal I_k)\right\}
        +U\,\one\!\left\{T_k(A^{(r)})=T_k(\mathcal I_k)\right\}
    \Bigr)\Biggr].
\end{aligned}
\label{eq:ahit-randomized-oracle}
\end{equation}
When \(F_k\ne\varnothing\), the practical \(p\)-value is
\[
    \hat p_{k}:=\max_{y\in F_k}p_{k}^{\star}(y)+\delta.
\]

Under exchangeability and the coverage condition in
Definition~\ref{def:extension-feasible-coverage},
both \(p_{k}^{\star}\) and \(\hat p_{k}\) satisfy
Condition~\ref{cond:extension-conservativeness}.

\subsection{B-Hit}
\label{app:bhit-pvalue-tie-breaking}

For B-Hit, the batch size \(N\) is fixed. For each
\(c\in\{1,\ldots,N\}\), the same rule gives
\begin{equation}
\begin{aligned}
    p_{c}^{\star}(y)
    :=\frac{1}{R+1}\Biggl[
    U &+ \sum_{r=1}^{R}
        \one\!\left\{\sum_{i\in A^{(r)}}y_i< c\right\} \\
    &\quad\times\Bigl(
        \one\!\left\{T_c(A^{(r)})>T_c(\mathcal I_N)\right\}
        +U\,\one\!\left\{T_c(A^{(r)})=T_c(\mathcal I_N)\right\}
    \Bigr)\Biggr].
\end{aligned}
\label{eq:bhit-randomized-oracle}
\end{equation}
When \(F_c\ne\varnothing\), the practical \(p\)-value is
\[
    \hat p_{c}:=\max_{y\in F_c}p_{c}^{\star}(y)+\delta.
\]
Under exchangeability and the coverage condition in
Definition~\ref{def:fixed-batch-feasible-coverage},
both \(p_{c}^{\star}\) and \(\hat p_{c}\) satisfy
Condition~\ref{cond:fixed-batch-conservativeness}.

\section{Two-Block Construction of the Feasible Set}

\subsection{A-Hit}
\label{app:ahit-two-block}

In \eqref{eq:extension-feasible-set}, we use the pooled sample to
construct a lower bound \(L_k\) on the total candidate hit
count \(S_k\). This bound allows the hits to occur anywhere
in the candidate sequence. However, if hits are more frequent among higher-scoring calibration observations,
we might also expect to find hits among higher-scoring candidate observations. We therefore
consider an alternative construction of \(F_k\) in which we partition
the pooled observations into two blocks by prediction score and
construct a separate lower bound in each block.

\paragraph{Score-based partition.}
Fix \(k\in\{c,\ldots,N\}\). Let \(\sigma_k\) denote the permutation
that orders the \(n+k\) pooled observations by decreasing
prediction score \(\hat f_i\), so that
$\hat f_{\sigma_k(1)}
    > \hat f_{\sigma_k(2)}
    > \cdots
    > \hat f_{\sigma_k(n+k)}.$
Here, \(\sigma_k(a)\) is the original pooled index of the observation at
rank \(a\). Thus, \(\sigma_k(a)\le n\) identifies a calibration
observation, whereas \(\sigma_k(a)>n\) identifies a candidate
observation in \(\mathcal I_k=\{n+1,\ldots,n+k\}\).

Starting from the top of the ranked list, we locate
the \(c\)-th candidate observation. Exactly \(c-1\) candidate observations appear before it, and exactly \(k-c\) candidate observations appear
after it. Its rank among all \(n+k\) pooled observations is
\begin{equation}
    j_k:=\min\left\{
        j:\sum_{a=1}^{j}\one\{\sigma_k(a)>n\}=c
    \right\}.
    \label{eq:app-ahit-two-block-rank}
\end{equation}
Thus, \(\sigma_k(j_k)\) is the index of the \(c\)-th candidate
observation in the score ordering. We use its position to divide the
remaining observations into two blocks. The lower block contains ranks \(1,\ldots,j_k-1\), and the
upper block contains ranks \(j_k+1,\ldots,n+k\). The candidate
observation at rank \(j_k\) is excluded from both blocks. Because the scores are ordered from largest
to smallest, the lower block contains the observations with scores
larger than \(\hat f_{\sigma_k(j_k)}\), whereas the upper block
contains those with smaller scores.

Let \(C_k^-\) and \(C_k^+\) denote the numbers of calibration
hits in the lower and upper blocks, respectively.
\begin{align}
    C_k^-
    &:=
    \sum_{a=1}^{j_k-1}
    \one\{\sigma_k(a)\le n\}
    Y_{\sigma_k(a)},
    \nonumber\\
    C_k^+
    &:=
    \sum_{a=j_k+1}^{n+k}
    \one\{\sigma_k(a)\le n\}
    Y_{\sigma_k(a)}.
    \label{eq:batch-confhit-observed-block-hits}
\end{align}
Let \(S_k^-\) and \(S_k^+\) denote the numbers of
candidate hits in the lower and upper blocks, respectively:
\begin{align}
    S_k^-
    &:=
    \sum_{a=1}^{j_k-1}
    \one\{\sigma_k(a)>n\}
    Y_{\sigma_k(a)},
    \nonumber\\
    S_k^+
    &:=
    \sum_{a=j_k+1}^{n+k}
    \one\{\sigma_k(a)>n\}
    Y_{\sigma_k(a)}.
    \label{eq:batch-confhit-generated-block-hits}
\end{align}
Both \(C_k^-\) and \(C_k^+\) are observed while \(S_k^-\) and \(S_k^+\)
are unobserved. The \(c\)-th candidate observation at rank \(j_k\) has response
\(Y_{\sigma_k(j_k)}\). Therefore, the total number of candidate hits
satisfies $S_k=S_k^- + Y_{\sigma_k(j_k)}+ S_k^+.$

We also need the numbers of candidate and calibration
observations in each block.
For the lower block, define
\[b_k^-:=c-1,\quad
    n_k^-:=(j_k-1)-(c-1)=j_k-c.\]
Here, \(b_k^-\) is the number of candidate observations and \(n_k^-\)
is the number of calibration observations in the lower block respectively. Their sum
is the lower-block size \(j_k-1\). Similarly, for the upper block, define
\[b_k^+:=k-c,\quad
    n_k^+:=n+k-j_k-(k-c)=n-j_k+c.\]

The sum of \(b_k^+\) and \(n_k^+\) is the upper-block size \(n+k-j_k\).

Let \([\mathcal Z_k]\) denote the unordered collection
\(\{(X_i,Y_i):i=1,\ldots,n+k\}\)
of pooled samples.
The following lemma gives the  distribution of candidate hit count in each block, i.e., \(S_k^-\) and \(S_k^+\).

\begin{lemma}[Blockwise hypergeometric distribution]
\label{lem:app-ahit-two-block-hypergeom}
Under the exchangeability condition in
Lemma~\ref{lem:extension-oracle-validity}, for every fixed
\(k\in\{c,\ldots,N\}\) and \(h\in\{-,+\}\),
\begin{equation}
    S_k^h
    \mid
    \bigl([\mathcal Z_k],j_k,C_k^h+S_k^h\bigr)
    \sim
    \operatorname{Hypergeom}
    \bigl(
        n_k^h+b_k^h,\,
        C_k^h+S_k^h,\,
        b_k^h
    \bigr).
    \label{eq:app-ahit-two-block-hypergeom}
\end{equation}
\end{lemma}

After partitioning the pooled observations into two blocks by prediction score,
we construct a lower bound on the candidate hit count in each block.
These bounds exclude candidate response realizations
that contain too few candidate hits in either block.
A possible realization \(y\in F_k\) is one that retains the
observed calibration responses, satisfies the null hypothesis,
and meets both lower bounds.

\paragraph{Blockwise lower bounds.}
Let \(s\in\{0,\ldots,b_k^h\}\) denote a  hypothetical value
for \(S_k^h\). We then examine a block
of \(n_k^h+b_k^h\) observations containing
\(C_k^h+s\) hits.
For this block, let \(X_k^h(s)\) be a random variable counts the hits among the  \(b_k^h\) candidate
observations. Then
\begin{equation}
    X_k^h(s)
    \sim
    \operatorname{Hypergeom}
    \bigl(
        n_k^h+b_k^h,\,
        C_k^h+s,\,
        b_k^h
    \bigr).
    \label{eq:app-ahit-two-block-hypothetical-hypergeom}
\end{equation}

The lower-tail probability
\(\PP(X_k^h(s)\le s)\)
measures how likely the \(b_k^h\) candidate observations
in block \(h\) are to receive \(s\) or fewer hits.
It is given by
\begin{equation}
\begin{split}
    \PP\left(
        X_k^h(s)\le s
    \right)
    =
    \sum_{x=0}^{s}
    \frac{
        \binom{C_k^h+s}{x}
        \binom{n_k^h+b_k^h-C_k^h-s}{b_k^h-x}
    }{
        \binom{n_k^h+b_k^h}{b_k^h}
    }.
\end{split}
    \label{eq:app-ahit-two-block-hypergeom-tail}
\end{equation}

We exclude the hypothetical value \(s\)
if this probability is at most a prespecified
deterministic threshold \(\eta_k^h\), i.e.,
\(\PP(X_k^h(s)\le s)\le\eta_k^h\).
Here, \(\eta_k^-,\eta_k^+\in[0,1)\) satisfy
\(\eta_k^-+\eta_k^+=\delta\), where \(\delta\) is
defined in
Definition~\ref{def:extension-feasible-coverage}.
The lower bound \(L_k^h\) on the unobserved candidate
hit count in block \(h\) is the smallest \(s\)
that is not excluded:
\begin{equation}
    L_k^h
    :=
    \min\left\{
        s\in\{0,\ldots,b_k^h\}:
        \PP\left(
            X_k^h(s)\le s
        \right)
        >
        \eta_k^h
    \right\}.
    \label{eq:app-ahit-two-block-lower-bound}
\end{equation}
By definition, \(S_k^h<L_k^h\) can occur only if \(S_k^h\) is excluded.
This gives the following coverage guarantee.
\begin{corollary}[Blockwise lower-bound coverage]
\label{cor:app-ahit-two-block-coverage}
Under the conditions of
Lemma~\ref{lem:app-ahit-two-block-hypergeom}, for every fixed \(k\in\{c,\ldots,N\}\)
and \(h\in\{-,+\}\),
\begin{equation}
\begin{aligned}
    &\PP(S_k^h<L_k^h)\le
    \PP\bigl(S_k^h\textnormal{ is excluded}\bigr)
    =
    \PP\!\left(
        \PP\!\left(X_k^h(S_k^h)\le S_k^h\right)
        \le\eta_k^h
    \right)\le
    \eta_k^h.
\end{aligned}
\label{eq:app-ahit-two-block-coverage}
\end{equation}
\end{corollary}

\paragraph{Feasible set construction.}
For a candidate response realization \(y\), write \(S_k^h(y)\) for
the candidate hit count in block \(h\). The total candidate hit count is
\(S_k(y)=S_k^-(y)+y_{\sigma_k(j_k)}+S_k^+(y)\).
Using these lower bounds, we define the feasible set
\begin{equation}
\begin{aligned}
    F_k:=\Bigl\{y\in\{0,1\}^{n+k}:\;
        y_i=Y_i,\quad i=1,\ldots,n, \quad
        S_k^-(y)\ge L_k^-,\quad S_k^+(y)\ge \quad L_k^+,S_k(y)\le c-1\Bigr\}.
\end{aligned}
\label{eq:app-ahit-two-block-feasible-set}
\end{equation}
On \(\calH_{0,k}\), the true response vector belongs to \(F_k\)
whenever both blockwise lower bounds hold. The union bound gives
\[
    \PP\!\left((Y_1,\ldots,Y_{n+k})\notin F_k,\;\calH_{0,k}\right)
    \le \PP(S_k^-<L_k^-)+\PP(S_k^+<L_k^+)
    \le \eta_k^-+\eta_k^+=\delta.
\]
Thus \(F_k\) satisfies Definition~\ref{def:extension-feasible-coverage},
and the practical \(p\)-value in \eqref{eq:extension-practical-pvalue}
satisfies Theorem~\ref{thm:extension-practical-validity}.

\paragraph{Computational efficiency.}
Here, \(F_k=\varnothing\) if and only if \(L_k^-+L_k^+>c-1\).
When \(F_k\ne\varnothing\), keep the calibration responses unchanged.
In each block \(h\in\{-,+\}\), assign binary response \(1\) to the
\(L_k^h\) candidate observations with the smallest prediction scores.
Assign response \(0\) to all remaining candidate observations,
including the observation at rank \(j_k\). This gives
\(S_k^h(y^\uparrow)=L_k^h\) for both blocks and \(y^\uparrow\in F_k\).
We evaluate \(\hat p_{k}^{\uparrow}\) using
\eqref{eq:extension-efficient-pvalue} and set it equal to \(\delta\)
when \(F_k=\varnothing\).
Under the conditions on \(T_k\) in
Corollary~\ref{cor:extension-efficient-validity}, the same bijection
argument gives
Condition~\ref{cond:extension-conservativeness}.

\subsection{B-Hit}
\label{app:bhit-two-block}

The feasible set \(F_c\) in \eqref{eq:fixed-batch-feasible-set}
uses the same lower bound \(L_N\) on the total candidate hit count
for every \(c\). We can also use the score-based partition in
Appendix~\ref{app:ahit-two-block} to construct a lower bound on
the candidate hit count in each block.

\paragraph{Score-based partition.}
Let \(\sigma_N\) denote the permutation obtained by sorting the
\(n+N\) pooled observations by decreasing prediction score, using
the same tie-breaking convention as in Appendix~\ref{app:ahit-two-block}.
We use the same score ordering for every \(c\).
For each \(c\in\{1,\ldots,N\}\), the rank of the \(c\)-th candidate
observation is
\[
    j_c:=\min\left\{
        j:\sum_{a=1}^{j}\one\{\sigma_N(a)>n\}=c
    \right\}.
\]
The lower block contains ranks \(1,\ldots,j_c-1\), and the upper
block contains ranks \(j_c+1,\ldots,n+N\). The candidate observation
at rank \(j_c\) is excluded from both blocks.
For \(h\in\{-,+\}\), let \(b_c^h\) and \(n_c^h\) denote the numbers
of candidate and calibration observations in block \(h\), respectively.
Thus,
\[
    (b_c^-,n_c^-)=(c-1,j_c-c),\qquad
    (b_c^+,n_c^+)=(N-c,n+c-j_c).
\]

\paragraph{Blockwise lower bounds.}
Let \(C_c^h\) and \(S_c^h\) denote the numbers of calibration and
candidate hits in block \(h\), respectively. For each fixed \(c\),
the blockwise hypergeometric distribution in
Appendix~\ref{app:ahit-two-block} applies with \(k=N\) under the
exchangeability condition in Lemma~\ref{lem:fixed-batch-oracle-validity}.
Thus,
\[
    S_c^h\mid\bigl([\mathcal Z_N],j_c,C_c^h+S_c^h\bigr)
    \sim\operatorname{Hypergeom}
    \bigl(n_c^h+b_c^h,\,C_c^h+S_c^h,\,b_c^h\bigr).
\]
Choose prespecified deterministic thresholds
\(\eta_c^-,\eta_c^+\in[0,1)\) satisfying
\(\eta_c^-+\eta_c^+=\delta\).
For a hypothetical candidate hit count \(s\), the block would contain
\(C_c^h+s\) hits. Let \(X_c^h(s)\) count the hits in the \(b_c^h\)
candidate positions under this hypothetical total. Its distribution
and the corresponding lower bound are
\begin{align*}
    X_c^h(s)&\sim\operatorname{Hypergeom}
        \bigl(n_c^h+b_c^h,\,C_c^h+s,\,b_c^h\bigr),\quad
    L_c^h:=\min\left\{
        s\in\{0,\ldots,b_c^h\}:
        \PP\!\left(X_c^h(s)\le s\right)>\eta_c^h
    \right\}.
\end{align*}
The blockwise coverage guarantee gives
\(\PP(S_c^h<L_c^h)\le\eta_c^h\) for each block.

\paragraph{Feasible set construction.}
For a candidate response realization \(y\), write \(S_c^h(y)\) for
the candidate hit count in block \(h\). The total candidate hit count
is \(S_N(y)=S_c^-(y)+y_{\sigma_N(j_c)}+S_c^+(y)\).
Using these lower bounds, we define
\begin{equation}
\begin{aligned}
    F_c:=\Bigl\{y\in\{0,1\}^{n+N}:\;
        y_i=Y_i,\quad i=1,\ldots,n,\quad
        S_c^-(y)\ge L_c^-,\quad S_c^+(y)\ge L_c^+,\quad S_N(y)\le c-1\Bigr\}.
\end{aligned}
\label{eq:app-bhit-two-block-feasible-set}
\end{equation}
On \(\calH_{0,c}\), the true response vector belongs to \(F_c\)
whenever both blockwise lower bounds hold. The union bound gives
\[
    \PP\!\left((Y_1,\ldots,Y_{n+N})\notin F_c,\;\calH_{0,c}\right)
    \le \PP(S_c^-<L_c^-)+\PP(S_c^+<L_c^+)
    \le\delta.
\]
Thus \(F_c\) satisfies Definition~\ref{def:fixed-batch-feasible-coverage},
and Theorem~\ref{thm:fixed-batch-practical-validity} applies to the
practical \(p\)-value in \eqref{eq:fixed-batch-practical-pvalue}.

\paragraph{Computational efficiency.}
Here, \(F_c=\varnothing\) if and only if \(L_c^-+L_c^+>c-1\).
In this case, set \(\hat p_{c}=\hat p_{c}^{\uparrow}=\delta\).
Otherwise, construct \(y^\uparrow\) for this \(c\) by keeping the
calibration responses unchanged and assigning response \(1\) to the
\(L_c^h\) candidate observations with the smallest prediction scores
in each block \(h\). Assign response \(0\) to all remaining candidate
observations, including the observation at rank \(j_c\).
We then evaluate \(\hat p_{c}^{\uparrow}\) using
\eqref{eq:fixed-batch-efficient-pvalue}.
When \(T_c\) is permutation invariant and nondecreasing in each
prediction score, the bijection argument in Appendix~\ref{app:ahit-two-block}
applies within each block. Thus, for each fixed \(c\) and prespecified
integer \(R\ge1\), \(\hat p_{c}^{\uparrow}\) satisfies
Condition~\ref{cond:fixed-batch-conservativeness}.

\section{Computational Efficiency Guarantees}

\subsection{A-Hit}
\label{app:ahit-efficient-computation}

To preserve conservativeness, we show that
\(p_{k}^{\star}(y^\uparrow)\) is at least as
conservative as \(p_{k}^{\star}(y)\) for every \(y\in F_k\).
We show this by constructing a bijection
\(g:\mathcal A_k\to\mathcal A_k\) that pairs
each subset \(A\), using responses \(y^\uparrow\),
with a subset \(g(A)\), using responses \(y\).
We require \(T_k\) to be nondecreasing in each
prediction score: increasing the score of any
observation in \(A\), while keeping all other
scores fixed, cannot decrease \(T_k(A)\).
The following lemma gives the properties of this
pairing.

\begin{lemma}[Bijection for \(y^\uparrow\)]
\label{lem:extension-extremal}
Suppose \(F_k\ne\varnothing\) and \(T_k\) is nondecreasing
in each prediction score.
For every \(y\in F_k\), there exists a bijection
\(g:\mathcal A_k\to\mathcal A_k\) with the following properties.
\begin{enumerate}[label=(\roman*), ref=\roman*, leftmargin=*, nosep]
    \item \label{eq:extension-bijection-fixed}
    For the candidate index set \(\mathcal I_k\), we have
    \(g(\mathcal I_k)=\mathcal I_k\).

    \item \label{eq:extension-assignment-comparison}
    For every \(A\in\mathcal A_k\) with
    \(\sum_{i\in g(A)}y_i< c\), we have
    \(\sum_{i\in A}y_i^\uparrow< c\).

    \item \label{eq:extension-bijection-score}
    For every \(A\in\mathcal A_k\) with
    \(\sum_{i\in g(A)}y_i< c\), we have
    \(T_k(A)\ge T_k(g(A))\).
\end{enumerate}
\end{lemma}
By the lemma, whenever \(g(A)\) satisfies both
conditions for contributing to the oracle
\(p\)-value under \(y\), its paired subset \(A\)
satisfies both conditions under \(y^\uparrow\).
This gives the following guarantee.

\begin{corollary}[Conservativeness of the efficient construction]
\label{cor:extension-efficient-validity}
Under the exchangeability condition in
Lemma~\ref{lem:extension-oracle-validity},
let \(F_k\) be defined by
\eqref{eq:extension-feasible-set}, with the lower bound
in \eqref{eq:extension-lower-bound}.
Suppose that \(T_k\) is permutation invariant and
nondecreasing in each prediction score.
Then, for every fixed \(k\in\{c,\ldots,N\}\)
and prespecified integer \(R\ge1\),
\(\hat p_{k}^{\uparrow}\) satisfies~\ref{cond:extension-conservativeness}.
\end{corollary}
The proofs of the lemma and corollary are in
Appendix~\ref{sec:proofs-extension}.

\subsection{B-Hit}
\label{app:bhit-algorithms}

\subsubsection{B-Hit Procedure}
\label{app:bhit-procedure}

\begin{algorithm}[H]
\small
\caption{B-Hit: Batch Hit Count Inference}
\label{alg:fixed-batch-overview}
\begin{algorithmic}[1]
\REQUIRE \(\mathcal D_{\mathrm{cal}}\);
    \(X_{n+1},\ldots,X_{n+N}\);
    \(N,\alpha\).
\ENSURE \(\hat c\), with \(\hat c=0\) if no rejection occurs.

\STATE Initialize \(c:=1\).
\WHILE{\(c\le N\)}
    \STATE Construction of \(p\)-values:
        Compute \(p_c\) using \(\mathcal D_{\mathrm{cal}}\)
        and \(X_{n+1},\ldots,X_{n+N}\).

    \STATE Design:
        Set \(\mathcal R_{\alpha}
        :=\{j\in\{1,\ldots,c\}:
        \;p_j\le \alpha/N\}\).

    \STATE Set \(c:=c+1\).
\ENDWHILE
\IF{\(\mathcal R_{\alpha}\ne\varnothing\)}
    \STATE Return \(\hat c:=\max\mathcal R_{\alpha}\).
\ENDIF
\end{algorithmic}
\end{algorithm}

\subsubsection{Computational Efficiency}
\label{app:bhit-efficient-computation}

As in Appendix~\ref{app:ahit-efficient-computation}, we establish
conservativeness by constructing a bijection
\(g:\mathcal A_N\to\mathcal A_N\) that pairs each subset \(A\),
using responses \(y^\uparrow\), with a subset \(g(A)\), using responses \(y\).
The following lemma gives the properties of this pairing.

\begin{lemma}[Bijection for \(y^\uparrow\)]
\label{lem:fixed-batch-extremal}
Suppose \(F_c\ne\varnothing\) and \(T_c\) is nondecreasing
in each prediction score.
For every \(y\in F_c\), there exists a bijection
\(g:\mathcal A_N\to\mathcal A_N\) with the following properties.
\begin{enumerate}[label=(\roman*), ref=\roman*, leftmargin=*, nosep]
    \item \label{eq:fixed-batch-bijection-fixed}
    For the candidate index set \(\mathcal I_N\), we have
    \(g(\mathcal I_N)=\mathcal I_N\).

    \item \label{eq:fixed-batch-assignment-comparison}
    For every \(A\in\mathcal A_N\) with
    \(\sum_{i\in g(A)}y_i< c\), we have
    \(\sum_{i\in A}y_i^\uparrow< c\).

    \item \label{eq:fixed-batch-bijection-score}
    For every \(A\in\mathcal A_N\) with
    \(\sum_{i\in g(A)}y_i< c\), we have
    \(T_c(A)\ge T_c(g(A))\).
\end{enumerate}
\end{lemma}

By the lemma, whenever \(g(A)\) satisfies both conditions for
contributing to the oracle \(p\)-value under \(y\), its paired subset
\(A\) satisfies both conditions under \(y^\uparrow\).
This gives the following guarantee.

\begin{corollary}[Conservativeness of the efficient construction]
\label{cor:fixed-batch-efficient-validity}
Under the exchangeability condition in Lemma~\ref{lem:fixed-batch-oracle-validity},
let \(F_c\) be defined by \eqref{eq:fixed-batch-feasible-set},
with the lower bound in \eqref{eq:fixed-batch-lower-bound}.
Suppose that \(T_c\) is permutation invariant and nondecreasing in each
prediction score.
Then, for every fixed \(c\in\{1,\ldots,N\}\) and prespecified integer
\(R\ge1\), \(\hat p_{c}^{\uparrow}\) satisfies~\ref{cond:fixed-batch-conservativeness}.
\end{corollary}

The efficient computation is summarized in Algorithm~\ref{alg:bhit-efficient}.

\begin{algorithm}[H]
\small
\caption{Efficient \(p\)-value Computation for B-Hit}
\label{alg:bhit-efficient}
\begin{algorithmic}[1]
\REQUIRE
    \(\{\hat f(X_i)\}_{i=1}^{n+N}\);
    \(\{Y_i\}_{i=1}^{n}\);
    \(L_N\);
    \(c\);
    \(R\), \(\delta\);
    \(T_c\).
\ENSURE \(\hat p_{c}^{\uparrow}\).

\IF{\(L_N>c-1\)}
    \STATE \textbf{return}
        \(\hat p_{c}^{\uparrow}:=\delta\).
\ENDIF

\STATE Set \(y_i^\uparrow:=Y_i\) for \(i=1,\ldots,n\)
    and \(y_i^\uparrow:=0\) for \(i=n+1,\ldots,n+N\).

\STATE Set \(y_i^\uparrow:=1\) for the \(L_N\) candidate observations
    with the smallest prediction scores, with ties broken as above.

\STATE Draw
    \(A^{(1)},\ldots,A^{(R)}
    \stackrel{\mathrm{i.i.d.}}{\sim}
    \Unif(\mathcal A_N)\).

\STATE Compute \(p_{c}^{\star}(y^\uparrow)\)
    using \eqref{eq:fixed-batch-oracle-pvalue}
    with \(Y_i=y_i^\uparrow\), \(i=1,\ldots,n+N\).

\STATE \textbf{return}
    \(\hat p_{c}^{\uparrow}
    :=\delta+p_{c}^{\star}(y^\uparrow)\).
\end{algorithmic}
\end{algorithm}

\section{Technical Proofs of A-Hit}
\label{sec:proofs-extension}

\newcounter{ahitauxlemma}[section]
\renewcommand{\theahitauxlemma}{\thesection.\arabic{ahitauxlemma}}

\begingroup
\setlength{\parindent}{0pt}
\setlength{\parskip}{3pt plus 1pt minus 1pt}

\noindent\textbf{Comparison between \(p\)-values.}
We compare the naive \(p\)-value
\(p_{k,\mathrm{naive}}\) in
\eqref{eq:extension-naive-pvalue}
with the oracle \(p\)-value \(p_k^\star(Y)\)
in \eqref{eq:extension-oracle-pvalue}.
We first establish Condition~\ref{cond:extension-conservativeness}
for \(p_{k,\mathrm{naive}}\) by showing that
\(p_{k}^{\star}(Y)\le p_{k,\mathrm{naive}}\). To test \(\calH_{0,k}\), the oracle
\(p\)-value in \eqref{eq:extension-oracle-pvalue} multiplies each term
in the sum for \(p_{k,\mathrm{naive}}\) by
\(\one\!\left\{\sum_{i\in A^{(r)}}Y_i< c\right\}\).
Thus, among the randomly sampled subsets \(A^{(r)}\) with
\(T_k(A^{(r)})\ge T_k(\mathcal I_k)\),
the oracle \(p\)-value \(p_{k}^{\star}(Y)\) in \eqref{eq:extension-oracle-pvalue} counts only those containing fewer than \(c\) hits.
Both \(p\)-values have the same leading \(1\) and denominator
\(R+1\), so \(p_{k}^{\star}(Y)\le p_{k,\mathrm{naive}}\).
Consequently, for every \(\alpha\in[0,1]\),
\[
    \PP\!\left(p_{k,\mathrm{naive}}\le\alpha,\;\calH_{0,k}\right)
    \le
    \PP\!\left(p_{k}^{\star}(Y)\le\alpha,\;\calH_{0,k}\right)
    \le \alpha.
\]
To see when \(p_{k}^{\star}(Y)\) is strictly smaller than
\(p_{k,\mathrm{naive}}\), subtract the two \(p\)-values:
\[
    p_{k,\mathrm{naive}}-p_{k}^{\star}(Y)
    =
    \frac{1}{R+1}\sum_{r=1}^{R}
    \one\!\left\{
        T_k(A^{(r)})\ge T_k(\mathcal I_k),\;
        \sum_{i\in A^{(r)}}Y_i\ge c
    \right\}.
\]
For our oracle \(p\)-value \(p_{k}^{\star}(Y)\), we choose
the smaller set of subsets \(A^{(r)}\in\mathcal A_k\) consistent with \(\calH_{0,k}\),
namely \(\{A^{(r)}\in\mathcal A_k:\sum_{i\in A^{(r)}}Y_i<c\}\).
Among these subsets, our oracle \(p\)-value counts only those satisfying
\(T_k(A^{(r)})\ge T_k(\mathcal I_k)\). To see how this restriction affects the two \(p\)-values,
we consider a single randomly sampled subset \(A^{(r)}\). Splitting the probability
\(\PP(T_k(A^{(r)})\ge T_k(\mathcal I_k))\) according to the number of hits in
\(A^{(r)}\) gives
\[
\begin{aligned}
    \PP\!\left(T_k(A^{(r)})\ge T_k(\mathcal I_k)\right)
    &=
    \PP\!\left(T_k(A^{(r)})\ge T_k(\mathcal I_k),\;
               \sum_{i\in A^{(r)}}Y_i<c\right)+\PP\!\left(T_k(A^{(r)})\ge T_k(\mathcal I_k),\;
               \sum_{i\in A^{(r)}}Y_i\ge c\right).
\end{aligned}
\]
When computing \(p_{k,\mathrm{naive}}\), we count the sampled subsets
\(A^{(r)}\) from both terms. When computing \(p_{k}^{\star}(Y)\),
we count only those from the first term. Therefore \(p_{k}^{\star}(Y)\) is strictly
smaller whenever at least one of the \(R\) sampled subsets
satisfies the conditions in the second term.

\noindent\textbf{A clipped-score representation of the oracle \(p\)-value.}
We can also write the oracle \(p\)-value \(p_{k}^{\star}(Y)\) using clipped score that
\citet{jin2023selection} use for conformal selection.
For each sampled subset \(A^{(r)}\), define the test statistic
\[
    T_k^{\mathrm{clip}}(A^{(r)})
    :=
    M\,\one\!\left\{\sum_{i\in A^{(r)}}Y_i\ge c\right\}
    -T_k(A^{(r)}),
\]
where \(M\) is a sufficiently large constant that exceeds the difference between the largest and smallest
values of \(T_k(A)\) over \(A\in\mathcal A_k\).
Under \(\calH_{0,k}\), the observed candidate sequence \(\mathcal I_k\)
contains \(S_k=\sum_{i\in\mathcal I_k}Y_i\) hits, with \(S_k<c\).
Thus \(\one\{S_k\ge c\}=0\), and the test statistic for \(\mathcal I_k\) is \(-T_k(\mathcal I_k)\).
A sampled subset \(A^{(r)}\) with fewer than \(c\) hits has clipped
score \(-T_k(A^{(r)})\), so it contributes \(1\) to the numerator
of \(p_{k}^{\star}(Y)\) exactly when
\(T_k(A^{(r)})\ge T_k(\mathcal I_k)\). A sampled subset \(A^{(r)}\) with at
least \(c\) hits has clipped score greater than \(-T_k(\mathcal I_k)\)
and therefore contributes \(0\) to the numerator. Hence
\[
    p_{k}^{\star}(Y)
    =
    \frac{1+\sum_{r=1}^{R}
        \one\!\left\{T_k^{\mathrm{clip}}(A^{(r)})
        \le -T_k(\mathcal I_k)\right\}}
         {R+1}.
\]
In conformal selection, \citet{jin2023selection} test \(H_j: Y_{n+j}\le c_j\) for each individual candidate \(j\), with the goal of selecting candidates whose outcomes satisfy \(Y_{n+j}>c_j\). They apply the Benjamini–Hochberg procedure to the resulting \(p\)-values and report the rejected indices as their selection set. For binary outcomes, they construct the candidate’s \(p\)-value using the clipped score \(My-\hat f(x)\), where \(y\) indicates whether an individual observation is a hit.
Our oracle \(p\)-value \(p_{k}^{\star}(Y)\) uses the same clipping idea to test whether the first \(k\) candidate observations contain at least \(c\) hits, i.e., we use \(\one\{\sum_{i\in A^{(r)}}Y_i\ge c\}\) in place of \(y\). We then show
that \(p_{k}^{\star}(Y)\) satisfies
Condition~\ref{cond:extension-conservativeness}.

\noindent\textbf{Proof of Lemma~\ref{lem:extension-oracle-validity}.}
Fix $k$ and $R$ as in the lemma, and let $\alpha\in[0,1]$.
We condition on the trained model $\hat f$, given which
the pooled observations are exchangeable.

We use the score ordering \(\sigma_k\) defined in
Appendix~\ref{app:ahit-two-block}. Let $\sigma_k$ order the pooled observations by decreasing
prediction score, so that
$\hat f_{\sigma_k(1)}>\cdots>\hat f_{\sigma_k(n+k)}$.
Set $A^{(0)}:=\mathcal I_k$ and, for $r=0,\ldots,R$, write
$\mathcal I^{(r)}:=\sigma_k^{-1}(A^{(r)})
=\{a:\sigma_k(a)\in A^{(r)}\}$.

For each $r=0,\ldots,R$, fix a set of ranks
$A_r\subseteq\{1,\ldots,n+k\}$ with $|A_r|=k$.
Write $\sigma_k(A_r):=\{\sigma_k(a):a\in A_r\}$ for the
original indices of the observations at these ranks. By definition,
$\mathcal I^{(r)}=\sigma_k^{-1}(A^{(r)})$, so
\[
    \{\mathcal I^{(r)}=A_r\}
    =
    \{\sigma_k^{-1}(A^{(r)})=A_r\}
    =
    \{A^{(r)}=\sigma_k(A_r)\}.
\]

First consider $r=1,\ldots,R$. Given $[\mathcal Z_k]$ and
$\sigma_k$, the set $\sigma_k(A_r)$ is fixed and has size $k$.
Since $A^{(r)}$ is uniform over $\mathcal A_k$ and independent
of the data and score ordering,
$\PP(A^{(r)}=\sigma_k(A_r)\mid[\mathcal Z_k],\sigma_k)
=|\mathcal A_k|^{-1}=\binom{n+k}{k}^{-1}$.
Independence of the $R$ draws therefore gives
\[
\begin{aligned}
    &\PP\!\left(
        \mathcal I^{(r)}=A_r,\ r=1,\ldots,R
        \,\middle|\,[\mathcal Z_k],\sigma_k
    \right)=
    \prod_{r=1}^{R}
    \PP\!\left(
        A^{(r)}=\sigma_k(A_r)
        \,\middle|\,[\mathcal Z_k],\sigma_k
    \right)
    =\binom{n+k}{k}^{-R}.
\end{aligned}
\]

For $r=0$, we have $A^{(0)}=\mathcal I_k$, so
$\{\mathcal I^{(0)}=A_0\}=\{\sigma_k(A_0)=\mathcal I_k\}$.
Let $\mathcal S^{n+k}$ be the set of permutations of
$\{1,\ldots,n+k\}$ and write
$\Pi_{k,A_0}:=\{\pi\in\mathcal S^{n+k}:\pi(A_0)=\mathcal I_k\}$.
Each $\pi\in\Pi_{k,A_0}$ maps the $k$ ranks in $A_0$
bijectively to $\mathcal I_k=\{n+1,\ldots,n+k\}$ and the
remaining $n$ ranks bijectively to $\{1,\ldots,n\}$.
There are $k!$ choices for the first bijection and $n!$ for
the second, so $|\Pi_{k,A_0}|=k!n!$.

Under the tie-breaking convention, exchangeability
gives $\PP(\sigma_k=\pi\mid[\mathcal Z_k])=1/(n+k)!$
for every $\pi\in\mathcal S^{n+k}$. Hence
\[
\begin{aligned}
    \PP(\mathcal I^{(0)}=A_0\mid[\mathcal Z_k])
    &=
    \PP(\sigma_k\in\Pi_{k,A_0}\mid[\mathcal Z_k])=
    \sum_{\pi\in\Pi_{k,A_0}}
    \PP(\sigma_k=\pi\mid[\mathcal Z_k])=
    \frac{k!n!}{(n+k)!}
    =\binom{n+k}{k}^{-1}.
\end{aligned}
\]

Finally, given $\sigma_k$, the event
$\{\mathcal I^{(0)}=A_0\}=\{\sigma_k(A_0)=\mathcal I_k\}$
is determined. Its indicator can therefore be taken outside the
inner conditional probability. By the tower property,
\[
\begin{aligned}
    &\PP\!\left(
        \mathcal I^{(r)}=A_r,\ r=0,\ldots,R
        \,\middle|\,[\mathcal Z_k]
    \right)=
    \mathbb E\!\left[
        \one\{\mathcal I^{(0)}=A_0\}
        \PP\!\left(
            \mathcal I^{(r)}=A_r,\ r=1,\ldots,R
            \,\middle|\,[\mathcal Z_k],\sigma_k
        \right)
        \,\middle|\,[\mathcal Z_k]
    \right]\\
    &\quad=
    \binom{n+k}{k}^{-R}
    \mathbb E\!\left[
        \one\{\mathcal I^{(0)}=A_0\}
        \,\middle|\,[\mathcal Z_k]
    \right]=
    \binom{n+k}{k}^{-R}
    \PP(\mathcal I^{(0)}=A_0\mid[\mathcal Z_k])
    =\binom{n+k}{k}^{-(R+1)}.
\end{aligned}
\]
This holds for every tuple $(A_0,\ldots,A_R)\in\mathcal A_k^{R+1}$.
Thus, given $[\mathcal Z_k]$, the rank subsets
$\mathcal I^{(0)},\ldots,\mathcal I^{(R)}$ are i.i.d.\
and uniform over $\mathcal A_k$.

For $r=0,\ldots,R$, define
$L_r:=\one\{\sum_{i\in A^{(r)}}Y_i< c\}$
and $T_r:=T_k(A^{(r)})$.
The same calculation holds given the unordered collection of
$(X_i,Y_i,\hat f_i)$, $i=1,\ldots,n+k$.
Under this conditioning, the responses and scores at each rank
are fixed. By permutation invariance of $T_k$, each $(L_r,T_r)$
is the same function of $\mathcal I^{(r)}$.
Hence the pairs $(L_0,T_0),\ldots,(L_R,T_R)$ are conditionally
exchangeable. Averaging over the scores preserves exchangeability
given $[\mathcal Z_k]$.

For each $i=0,\ldots,R$, define
$P_i:=(R+1)^{-1}\sum_{r=0}^{R}L_r\one\{T_r\ge T_i\}$.
Let $S_\alpha:=\{i\in\{0,\ldots,R\}:L_i=1,\ P_i\le\alpha\}$.
If $S_\alpha=\varnothing$, then $|S_\alpha|/(R+1)=0\le\alpha$.
Otherwise, choose $j\in S_\alpha$ such that
$T_j=\min_{i\in S_\alpha}T_i$.
Every $r\in S_\alpha$ satisfies $L_r=1$ and $T_r\ge T_j$.
Therefore,
\[
    |S_\alpha|
    =\sum_{r=0}^{R}\one\{r\in S_\alpha\}
    \le\sum_{r=0}^{R}L_r\one\{T_r\ge T_j\}
    =(R+1)P_j
    \le(R+1)\alpha,
\]
where the last inequality uses $j\in S_\alpha$.
Consequently, $|S_\alpha|/(R+1)\le\alpha$ for every realization,
including ties among the $T_r$.

Relabeling the pairs $(L_i,T_i)$ relabels the pairs $(L_i,P_i)$
in the same way. Their conditional exchangeability therefore gives
\[
\begin{aligned}
    &\PP(L_0=1,P_0\le\alpha\mid[\mathcal Z_k])=
    \frac{1}{R+1}\sum_{i=0}^{R}
    \PP(L_i=1,P_i\le\alpha\mid[\mathcal Z_k])\\
    &\quad=
    \mathbb E\!\left[
        \frac{1}{R+1}\sum_{i=0}^{R}\one\{L_i=1,P_i\le\alpha\}
        \,\middle|\,[\mathcal Z_k]
    \right]=
    \mathbb E\!\left[
        \frac{|S_\alpha|}{R+1}
        \,\middle|\,[\mathcal Z_k]
    \right]
    \le\alpha.
\end{aligned}
\]

It remains to identify $P_0$ on the null event.
Since $A^{(0)}=\mathcal I_k$, we have
$L_0=\one\{\calH_{0,k}\}$ and $T_0=T_k(\mathcal I_k)$.
On $\calH_{0,k}$, the self-comparison term equals one, so
\[
\begin{aligned}
    P_0
    &=
    \frac{L_0\one\{T_0\ge T_0\}
        +\sum_{r=1}^{R}L_r\one\{T_r\ge T_0\}}{R+1}=
    \frac{1+\sum_{r=1}^{R}L_r\one\{T_r\ge T_0\}}{R+1}
    =p_{k}^{\star}(Y).
\end{aligned}
\]
Hence $\{p_{k}^{\star}(Y)\le\alpha,\ \calH_{0,k}\}
=\{L_0=1,P_0\le\alpha\}$.
Averaging over $[\mathcal Z_k]$ and the trained model yields
\[
\begin{aligned}
    \PP\!\left(p_{k}^{\star}(Y)\le\alpha,\ \calH_{0,k}\right)
    &=
    \mathbb E\!\left[
        \PP\!\left(L_0=1,P_0\le\alpha
            \,\middle|\,[\mathcal Z_k],\hat f\right)
    \right]\le\alpha.
\end{aligned}
\]
\hfill$\square$

\noindent\textbf{Proof of Lemma~\ref{lem:extension-block-hypergeom}.}
Fix $k\in\{c,\ldots,N\}$ and condition on $[\mathcal Z_k]$.
The unordered pooled sample fixes the total number of hits,
$C+S_k=\sum_{i=1}^{n+k}Y_i$, and the total number of non-hits,
$n+k-(C+S_k)=\sum_{i=1}^{n+k}(1-Y_i)$.

By exchangeability, the $(n+k)!$ assignments of the pooled
observations to the original indices are equally likely.
For any fixed $k$ observations in the pool, there are $k!$ ways
to assign them to $\mathcal I_k=\{n+1,\ldots,n+k\}$ and $n!$
ways to assign the remaining observations to $\{1,\ldots,n\}$.
Thus the conditional probability that these $k$ observations
occupy $\mathcal I_k$ is
$k!n!/(n+k)!=\binom{n+k}{k}^{-1}$.

For $s\in\{0,\ldots,k\}$, the event $\{S_k=s\}$ holds exactly
when the observations at $\mathcal I_k$ include $s$ hits and
$k-s$ non-hits. There are $\binom{C+S_k}{s}$ choices for the
hits and $\binom{n+k-(C+S_k)}{k-s}$ choices for the non-hits.
Each pair of choices gives one size-$k$ subset. Summing over
these subsets gives
\[
\begin{aligned}
    \PP\!\left(S_k=s\,\middle|\,[\mathcal Z_k]\right)
    &=
    \binom{C+S_k}{s}
    \binom{n+k-(C+S_k)}{k-s}
    \frac{k!\,n!}{(n+k)!}=
    \frac{
        \binom{C+S_k}{s}
        \binom{n+k-(C+S_k)}{k-s}
    }{
        \binom{n+k}{k}
    }.
\end{aligned}
\]
Here $\binom{a}{b}=0$ if $b<0$ or $b>a$.
This is the mass function of
$\operatorname{Hypergeom}(n+k,C+S_k,k)$, proving
\eqref{eq:extension-block-hypergeom}.
\hfill$\square$

\refstepcounter{ahitauxlemma}\label{lem:ahit-aux-discrete-cdf}
\noindent\textbf{Lemma~\ref{lem:ahit-aux-discrete-cdf}
(Super-uniformity of a discrete CDF evaluated at its random variable).} \\
Let $X$ have finite support and CDF $F(x):=\PP(X\le x)$.
Then $\PP(F(X)\le t)\le t$ for every $t\in[0,1]$.

\noindent\textbf{Proof.}
Fix $t\in[0,1]$ and write the support of $X$ as
$x_1<\cdots<x_m$.
If $F(x_1)>t$, then $F(X)\ge F(x_1)>t$ almost surely, so
$\PP(F(X)\le t)=0$.

Otherwise, let $j_t:=\max\{j\in\{1,\ldots,m\}:F(x_j)\le t\}$.
Since $F$ is nondecreasing, $F(x_j)\le t$ if and only if
$j\le j_t$. Therefore,
\[
\begin{aligned}
    \PP(F(X)\le t)
    &=\sum_{j=1}^{m}\one\{F(x_j)\le t\}\PP(X=x_j)=\sum_{j=1}^{j_t}\PP(X=x_j)
    =F(x_{j_t})
    \le t.
\end{aligned}
\]
\hfill$\square$

\noindent\textbf{Proof of Corollary~\ref{cor:extension-block-coverage}.}
Fix $k\in\{c,\ldots,N\}$ and $\delta\in[0,1)$.
Condition on $[\mathcal Z_k]$ and let
$G(s):=\PP(S_k\le s\mid[\mathcal Z_k])$.
The pooled hit count $C+S_k$ is fixed under this conditioning.
By Lemma~\ref{lem:extension-block-hypergeom}, for each
$s\in\{0,\ldots,k\}$,
\[
    G(s)
    =
    \sum_{x=0}^{s}
    \frac{
        \binom{C+S_k}{x}
        \binom{n+k-(C+S_k)}{k-x}
    }{
        \binom{n+k}{k}
    }.
\]

At the true candidate hit count $s=S_k$, the hypothetical pooled
hit count $C+s$ equals $C+S_k$. Thus the hypergeometric tail in
\eqref{eq:batch-confhit-hypergeom-tail}, computed at the realized
counts $C$ and $S_k$, is
\[
    \PP\!\left(X_k(S_k)\le S_k\right)
    =
    \sum_{x=0}^{S_k}
    \frac{
        \binom{C+S_k}{x}
        \binom{n+k-C-S_k}{k-x}
    }{
        \binom{n+k}{k}
    }
    =G(S_k).
\]
Since $\PP(X_k(k)\le k)=1>\delta$, the minimum defining $L_k$
in \eqref{eq:extension-lower-bound} exists.
For every $s<L_k$ in $\{0,\ldots,k\}$, the definition of $L_k$
gives $\PP(X_k(s)\le s)\le\delta$. Thus,
\[
    \{S_k<L_k\}
    \subseteq
    \{S_k\textnormal{ is excluded}\}
    =
    \{G(S_k)\le\delta\}.
\]

Given $[\mathcal Z_k]$, the random variable $S_k$ has finite
support and CDF $G$. Applying Lemma~\ref{lem:ahit-aux-discrete-cdf}
to this conditional distribution gives
$\PP(G(S_k)\le\delta\mid[\mathcal Z_k])\le\delta$
almost surely. Taking expectations yields
\[
\begin{aligned}
    \PP(S_k<L_k)
    &\le \PP(S_k\textnormal{ is excluded})=\mathbb E\!\left[
        \PP\!\left(G(S_k)\le\delta\mid[\mathcal Z_k]\right)
    \right]
    \le\delta.
\end{aligned}
\]
In particular, for $\mathcal E_k:=\{S_k\ge L_k\}$,
$\PP(\mathcal E_k^c)=\PP(S_k<L_k)\le\delta$.
\hfill$\square$

\refstepcounter{ahitauxlemma}\label{lem:ahit-aux-null-feasible}
\noindent\textbf{Lemma~\ref{lem:ahit-aux-null-feasible}
(Feasibility of the true response realization).} \\
Let $Y:=(Y_1,\ldots,Y_{n+k})$. Then
$\mathcal E_k\cap\calH_{0,k}\subseteq\{Y\in F_k\}$ and
$\calH_{0,k}\cap\{F_k=\varnothing\}\subseteq\mathcal E_k^c$.

\noindent\textbf{Proof.}
For $y=Y$, the calibration constraints $y_i=Y_i$ hold for
$i=1,\ldots,n$, and the candidate hit count is
$S_k(Y)=\sum_{j=1}^{k}Y_{n+j}=S_k$.
Substituting $y=Y$ into \eqref{eq:extension-feasible-set} gives
\[
\begin{aligned}
    \{Y\in F_k\}
    &=\{S_k(Y)\ge L_k\}\cap\{S_k(Y)<c\}=\{S_k\ge L_k\}\cap\{S_k<c\}
    =\mathcal E_k\cap\calH_{0,k}.
\end{aligned}
\]
This proves the first inclusion. For the second, $F_k=\varnothing$
implies $Y\notin F_k$. Hence
\[
    \calH_{0,k}\cap\{F_k=\varnothing\}
    \subseteq
    \calH_{0,k}\cap\{Y\notin F_k\}
    =
    \calH_{0,k}\cap\mathcal E_k^c
    \subseteq
    \mathcal E_k^c.
\]
\hfill$\square$

\noindent\textbf{Proof of Lemma~\ref{lem:extension-extremal}.}
Fix $k\in\{c,\ldots,N\}$. By construction, $0\le L_k\le k$.
If $y\in F_k$, then $L_k\le S_k(y)< c$.
Conversely, if $L_k\le c-1$, the prescribed $y^\uparrow$
keeps the calibration responses fixed and has exactly $L_k$
candidate hits. Thus $y^\uparrow\in F_k$, proving
$F_k\ne\varnothing\iff L_k\le c-1$.

Fix $y\in F_k$. Since $S_k(y)\ge L_k$, we can retain exactly
$L_k$ of its candidate hits and set the remaining candidate
responses to zero. For definiteness, retain the $L_k$ hits with
the smallest original indices. Keep the calibration responses fixed.
The resulting vector $\bar y$ satisfies $\bar y\le y$ coordinatewise
and $S_k(\bar y)=L_k=S_k(y^\uparrow)$.

Within $\mathcal I_k$, the two vectors have the same number of hits.
After removing the positions where both have response $1$, there are
therefore equally many positions with
$(y_i^\uparrow,\bar y_i)=(1,0)$ and with
$(y_j^\uparrow,\bar y_j)=(0,1)$.
List the positions of each type in increasing index order and pair
them in that order as $(i_r,j_r)$, $r=1,\ldots,d$.
Use the scores $\hat f_i$ from Section~\ref{sec:extension-computation}
both to order the candidate observations and to evaluate $T_k$.
Since $y^\uparrow$ assigns response $1$ to the $L_k$ candidate
observations with the smallest scores, each pair satisfies
$\hat f_{i_r}\le\hat f_{j_r}$.
Set $y^{(0)}:=y^\uparrow$. For $r=1,\ldots,d$, obtain $y^{(r)}$
from $y^{(r-1)}$ by changing the responses at $(i_r,j_r)$ from
$(1,0)$ to $(0,1)$. Each mismatched position appears in exactly
one pair, so $y^{(d)}=\bar y$.

For $A\in\mathcal A_k$ and $r=0,\ldots,d$, write
$J_r(A):=\one\{\sum_{i\in A}y_i^{(r)}< c\}$.
Let $\tau_r$ exchange $i_r$ and $j_r$ and fix all other indices,
and write $\tau_r(A)=\{\tau_r(i):i\in A\}$. Define
\[
    g_r(A):=
    \begin{cases}
        A,         & J_{r-1}(A)=J_r(A),\\
        \tau_r(A), & J_{r-1}(A)\ne J_r(A).
    \end{cases}
\]
Exchanging both the responses and the corresponding indices preserves
the hit count:
$\sum_{i\in\tau_r(A)}y_i^{(r)}=\sum_{i\in A}y_i^{(r-1)}$.
Applying this identity to $\tau_r(A)$ also gives
$\sum_{i\in\tau_r(A)}y_i^{(r-1)}=\sum_{i\in A}y_i^{(r)}$.
Hence $J_r(\tau_r(A))=J_{r-1}(A)$ and
$J_{r-1}(\tau_r(A))=J_r(A)$.
If the indicators agree at $A$, then $g_r$ fixes $A$.
If they differ at $A$, they also differ at $\tau_r(A)$, so
$g_r(A)=\tau_r(A)$ and $g_r(\tau_r(A))=A$.
Thus $g_r(g_r(A))=A$ for every $A$, proving that $g_r$ is a
bijection of $\mathcal A_k$. In both cases,
$J_r(g_r(A))=J_{r-1}(A)$.
Moreover, $i_r,j_r\in\mathcal I_k$ gives
$\tau_r(\mathcal I_k)=\mathcal I_k$, so $g_r$ fixes $\mathcal I_k$.

Now suppose $J_{r-1}(A)=1$. If $g_r(A)=A$, then
$T_k(g_r(A))=T_k(A)$. Otherwise, $J_r(A)=0$, so the hit count
in $A$ increases from at most $c-1$ to at least $c$. Since only
the responses at $i_r$ and $j_r$ change,
\[
    \sum_{i\in A}y_i^{(r)}-\sum_{i\in A}y_i^{(r-1)}
    =\one\{j_r\in A\}-\one\{i_r\in A\}.
\]
The increase therefore requires $j_r\in A$ and $i_r\notin A$.
It follows that $g_r(A)=(A\setminus\{j_r\})\cup\{i_r\}$.
This replaces the score $\hat f_{j_r}$ by
$\hat f_{i_r}\le\hat f_{j_r}$ and keeps every other score in $A$
fixed. Since $T_k$ is nondecreasing in each prediction score,
$T_k(g_r(A))\le T_k(A)$.

Define $g_{k,y}:=g_d\circ\cdots\circ g_1$, with the empty
composition equal to the identity. Each $g_r$ is a bijection and
fixes $\mathcal I_k$, so $g_{k,y}$ has both properties.
For $A\in\mathcal A_k$, set $D^{(0)}:=A$ and
$D^{(r)}:=g_r(D^{(r-1)})$. Then $D^{(d)}=g_{k,y}(A)$, and
$J_r(D^{(r)})=J_{r-1}(D^{(r-1)})$ at each step.

Suppose $\sum_{i\in g_{k,y}(A)}y_i< c$.
Since $y^{(d)}=\bar y\le y$, we have
\[
    \sum_{i\in D^{(d)}}y_i^{(d)}
    =\sum_{i\in g_{k,y}(A)}\bar y_i
    \le\sum_{i\in g_{k,y}(A)}y_i
    \le c-1.
\]
Thus $J_d(D^{(d)})=1$. The indicator is preserved at every step,
so $J_0(A)=1$ and $\sum_{i\in A}y_i^\uparrow< c$.
Moreover, $J_{r-1}(D^{(r-1)})=1$ at each step, so the score
comparison above gives $T_k(D^{(r)})\le T_k(D^{(r-1)})$.
Consequently,
\[
    T_k(g_{k,y}(A))=T_k(D^{(d)})\le T_k(D^{(0)})=T_k(A).
\]
Taking $g:=g_{k,y}$ proves \eqref{eq:extension-bijection-fixed},
\eqref{eq:extension-assignment-comparison}, and
\eqref{eq:extension-bijection-score}.

All choices are fixed before the subset draws. If $y=y^\uparrow$,
then $\bar y=y^\uparrow$, $d=0$, and
$g_{k,y^\uparrow}=\operatorname{id}$.
\hfill$\square$

\noindent\textbf{Proof of Theorem~\ref{thm:extension-practical-validity}.}
Fix $k\in\{c,\ldots,N\}$, a prespecified integer $R\ge1$,
and $\alpha\in[0,1]$. Write $Y:=(Y_1,\ldots,Y_{n+k})$.
Since $F_k$ satisfies Definition~\ref{def:extension-feasible-coverage},
we have $\PP(Y\notin F_k,\ \calH_{0,k})\le\delta$.

If $\alpha<\delta$, then $\hat p_{k}\ge\delta>\alpha$, so
$\PP(\hat p_{k}\le\alpha,\ \calH_{0,k})=0$.

Now suppose $\alpha\ge\delta$. On $\{Y\in F_k\}$, the maximum
in \eqref{eq:extension-practical-pvalue} includes the true response
vector $Y$. Hence
\[
    p_{k}^{\star}(Y)
    \le \max_{y\in F_k}p_{k}^{\star}(y)
    =\hat p_{k}-\delta.
\]
Thus, if $Y\in F_k$ and $\hat p_{k}\le\alpha$, then
$p_{k}^{\star}(Y)\le\alpha-\delta$.
Since $\alpha-\delta\in[0,1]$,
Lemma~\ref{lem:extension-oracle-validity} gives
$\PP(p_{k}^{\star}(Y)\le\alpha-\delta,\ \calH_{0,k})
\le\alpha-\delta$.

Splitting according to whether $Y\in F_k$ gives
\[
\begin{aligned}
    \PP(\hat p_{k}\le\alpha,\ \calH_{0,k})
    &=
    \PP(\hat p_{k}\le\alpha,\ \calH_{0,k},\ Y\notin F_k)+
    \PP(\hat p_{k}\le\alpha,\ \calH_{0,k},\ Y\in F_k)\\
    &\le
    \PP(Y\notin F_k,\ \calH_{0,k})
    +\PP(p_{k}^{\star}(Y)\le\alpha-\delta,\ \calH_{0,k})\\
    &\le\delta+(\alpha-\delta)
    =\alpha.
\end{aligned}
\]
\hfill$\square$

\noindent\textbf{Proof of Corollary~\ref{cor:extension-efficient-validity}.}
Fix $k\in\{c,\ldots,N\}$, a prespecified integer $R\ge1$,
and $\alpha\in[0,1]$. Write $Y:=(Y_1,\ldots,Y_{n+k})$
and $E:=\{Y\in F_k\}$.
By Lemma~\ref{lem:ahit-aux-null-feasible},
$\calH_{0,k}\cap\{S_k\ge L_k\}\subseteq E$.
Thus $\calH_{0,k}\cap E^c\subseteq\{S_k<L_k\}$, and
Corollary~\ref{cor:extension-block-coverage} gives
$\PP(\calH_{0,k}\cap E^c)\le\PP(S_k<L_k)\le\delta$.

On $E$, take $g:=g_{k,Y}$ from Lemma~\ref{lem:extension-extremal}.
On $E^c$, take $g:=\operatorname{id}$.
For $r=1,\ldots,R$, set $B^{(r)}:=g(A^{(r)})$.

Condition on the pooled observations $(X_i,Y_i)_{i=1}^{n+k}$
and the trained model $\hat f$. Also condition on the
tie-breaking variables $\epsilon_1,\ldots,\epsilon_{n+k}$.
Under this conditioning, $g$ is a fixed bijection of $\mathcal A_k$.

Fix $A_1,\ldots,A_R\in\mathcal A_k$. For each $r$, we have
$\{B^{(r)}=A_r\}=\{A^{(r)}=g^{-1}(A_r)\}$.
Since $g^{-1}(A_r)$ is a fixed element of $\mathcal A_k$,
the independent uniform draws give, under the same conditioning,
\[
\begin{aligned}
    \PP\!\left(B^{(r)}=A_r,\ r=1,\ldots,R\right)
    &=
    \prod_{r=1}^{R}
    \PP\!\left(A^{(r)}=g^{-1}(A_r)\right)=
    \prod_{r=1}^{R}\frac{1}{|\mathcal A_k|}
    =|\mathcal A_k|^{-R}.
\end{aligned}
\]
This conditional probability is constant over all values of the
conditioning variables. Thus $B^{(1)},\ldots,B^{(R)}$ are
i.i.d.\ $\Unif(\mathcal A_k)$ and independent of the pooled
observations, the trained model, and the tie-breaking variables.

For a response vector $z$ and $A\in\mathcal A_k$, write
$V_z(A):=\one\{\sum_{i\in A}z_i< c,\,
T_k(A)\ge T_k(\mathcal I_k)\}$.
Let $q:=(1+\sum_{r=1}^{R}V_Y(B^{(r)}))/(R+1)$ be the oracle
$p$-value evaluated at the true responses using the transformed
draws. The transformed draws have the same conditional distribution
as the original draws. Hence, for every $t\in[0,1]$,
Lemma~\ref{lem:extension-oracle-validity} gives
\[
    \PP(q\le t,\ \calH_{0,k})
    =
    \PP\!\left(p_{k}^{\star}(Y)\le t,\ \calH_{0,k}\right)
    \le t.
\]

Now suppose $E$ holds. If $V_Y(B^{(r)})=1$, then
$\sum_{i\in B^{(r)}}Y_i<c$ and
$T_k(B^{(r)})\ge T_k(\mathcal I_k)$.
Since $B^{(r)}=g_{k,Y}(A^{(r)})$,
\eqref{eq:extension-assignment-comparison} and
\eqref{eq:extension-bijection-score} give
\[
    \sum_{i\in A^{(r)}}y_i^\uparrow< c,
    \qquad
    T_k(A^{(r)})\ge T_k(B^{(r)})\ge T_k(\mathcal I_k).
\]
Thus $V_Y(B^{(r)})=1$ implies $V_{y^\uparrow}(A^{(r)})=1$,
so $V_Y(B^{(r)})\le V_{y^\uparrow}(A^{(r)})$ for every $r$.
Summing over $r$ gives
\[
\begin{aligned}
    q
    &=
    \frac{1+\sum_{r=1}^{R}V_Y(B^{(r)})}{R+1}
    \le
    \frac{1+\sum_{r=1}^{R}V_{y^\uparrow}(A^{(r)})}{R+1}=p_{k}^{\star}(y^\uparrow)
    =\hat p_{k}^{\uparrow}-\delta,
\end{aligned}
\]
where the last equality uses $F_k\ne\varnothing$ on $E$.

If $\alpha<\delta$, then $\hat p_{k}^{\uparrow}\ge\delta>\alpha$,
so $\PP(\hat p_{k}^{\uparrow}\le\alpha,\ \calH_{0,k})=0$.
For $\alpha\ge\delta$, on $E$ we have
$\hat p_{k}^{\uparrow}\le\alpha\implies q\le\alpha-\delta$.
Splitting according to whether $Y\in F_k$ gives
\[
\begin{aligned}
    \PP(\hat p_{k}^{\uparrow}\le\alpha,\ \calH_{0,k})
    &=
    \PP(\hat p_{k}^{\uparrow}\le\alpha,\ \calH_{0,k},\ E^c)+
    \PP(\hat p_{k}^{\uparrow}\le\alpha,\ \calH_{0,k},\ E)\\
    &\le
    \PP(\calH_{0,k}\cap E^c)
    +\PP(q\le\alpha-\delta,\ \calH_{0,k})\\
    &\le\delta+(\alpha-\delta)
    =\alpha.
\end{aligned}
\]
\hfill$\square$

\noindent\textbf{Proof of Theorem~\ref{thm:extension-main}.}
Because $\hat k\in\{0\}\cup\{c,\ldots,N\},$
the following equality holds pointwise:
\[
    \mathbf 1\left\{
        \hat k\ge c,\;
        \sum_{j=1}^{\hat k}Y_{n+j}<c
    \right\}
    =
    \sum_{k=c}^{N}
    \mathbf 1\{\hat k=k\}
    \mathbf 1\left\{
        \sum_{j=1}^{k}Y_{n+j}<c
    \right\}.
\]
Indeed, if $\hat k=0$, then the event on the left is false and every
term on the right equals zero. If $\hat k=q\in\{c,\ldots,N\}$, then
only the term indexed by $k=q$ can be nonzero, and the right-hand side
reduces to the indicator of
$\sum_{j=1}^{\hat k}Y_{n+j}<c$.

Since $\calH_{0,k}
    =
    \left\{
        \sum_{j=1}^{k}Y_{n+j}<c
    \right\},$
we have
\[
    \mathbf 1\left\{
        \hat k\ge c,\;
        \sum_{j=1}^{\hat k}Y_{n+j}<c
    \right\}
    =
    \sum_{k=c}^{N}
    \mathbf 1\{\hat k=k\}
    \mathbf 1\{\calH_{0,k}\}.
\]
In \eqref{eq:extension-selection}, each $p_j$ is the value from the test
at length $j$. The same value is used at every later length.
If $\hat k=k$ for $k\in\{c,\ldots,N\}$, then
$k\in\mathcal R_\alpha$ and $\frac{1}{N-c+1}>0$. Thus $p_k\le \frac{\alpha}{N-c+1},$
and hence $\{\hat k=k\}
    \subseteq
    \{p_k\le \frac{\alpha}{N-c+1}\}.$
Therefore,
\begin{align*}
    \mathbf 1\left\{
        \hat k\ge c,\;
        \sum_{j=1}^{\hat k}Y_{n+j}<c
    \right\}
    &\le
    \sum_{k=c}^{N}
    \mathbf 1\{\calH_{0,k}\}
    \mathbf 1\{p_k\le \frac{\alpha}{N-c+1}\}.
\end{align*}
Taking expectations and using linearity,
\begin{align*}
    \mathbb P\left(
        \hat k\ge c,\;
        \sum_{j=1}^{\hat k}Y_{n+j}<c
    \right)
    &\le
    \sum_{k=c}^{N}
    \mathbb P\left(
        p_k\le \frac{\alpha}{N-c+1}, \calH_{0,k}
    \right).
\end{align*}
Since $N-c+1\ge1$, $0\le \frac{1}{N-c+1}\le1,$
and therefore $\frac{\alpha}{N-c+1}\in[0,1]$. Applying
Condition~\ref{cond:extension-conservativeness}
separately for every fixed $k$ with
$\mathbb P(\calH_{0,k})>0$ at level $\frac{\alpha}{N-c+1}$ gives $\mathbb P\left(
        \calH_{0,k},
        p_k\le \frac{\alpha}{N-c+1}
    \right)
    \le
    \frac{\alpha}{N-c+1}.$
If $\mathbb P(\calH_{0,k})=0$, the same bound holds
because the joint probability is zero.
Consequently,
\begin{align*}
    \mathbb P\left(
        \hat k\ge c,\;
        \sum_{j=1}^{\hat k}Y_{n+j}<c
    \right)
    &\le
    \sum_{k=c}^{N}\frac{\alpha}{N-c+1}
    =
    \alpha\sum_{k=c}^{N}\frac{1}{N-c+1}
    \le\alpha.
\end{align*}
No independence across different values of $k$ among the candidate-specific
$p$-values or Monte Carlo subsets is used.
The argument uses the joint conservativeness bound in
Condition~\ref{cond:extension-conservativeness}
for each fixed $k$.
\hfill$\square$
\par\endgroup

\section{Additional Details on the Simulation Studies}
\label{app:simulation-details}

\subsection{Synthetic Data Regime}
\label{app:synthetic-data}

We generate features and binary responses as
\[
X\sim\mathcal N_p(0,I_p),
\qquad
Y\mid X\sim\operatorname{Bernoulli}(\pi(X)),
\]
where $p=10$, $Y=1$ denotes a hit, and
$\pi(x)=\Pr(Y=1\mid X=x)$ is the true hit probability.
We construct $\pi$ from a fixed nonlinear function
$F^\star$, as described below.

Following the random-function construction of
\citet{friedman2001greedy},
we construct $F^\star$ as a weighted sum of $20$
nonlinear functions:
\[
F^\star(x)=\sum_{\ell=1}^{20}a_\ell g_\ell(z_\ell),
\quad
z_\ell=
(x_{P_\ell(1)},\ldots,x_{P_\ell(n_\ell)})^\top.
\]
Each function $g_\ell$ uses $n_\ell$ randomly selected
feature coordinates and has weight $a_\ell$.
For each $\ell\in\{1,\ldots,20\}$, we independently draw
$a_\ell\sim\operatorname{Unif}[-1,1]$ and set
$n_\ell=\min\{p,\lfloor1.5+r_\ell\rfloor\},$ where $r_\ell$ is an exponential
variable with mean $2$.
We draw $P_\ell$ uniformly from the permutations of
$\{1,\ldots,p\}$ and use its first $n_\ell$ entries
to select the coordinates in $z_\ell$.

Given $n_\ell$, we define $g_\ell$ by
\[
g_\ell(z)=
\exp\!\left\{
-\frac12(z-\mu_\ell)^\top V_\ell(z-\mu_\ell)
\right\}.
\]
To construct these quantities, we independently draw
$\mu_\ell\sim\mathcal N_{n_\ell}(0,I_{n_\ell})$,
a uniformly distributed orthogonal matrix
$U_\ell\in\mathbb R^{n_\ell\times n_\ell}$, and
$v_{j\ell}\sim\operatorname{Unif}[0.1,2]$ for
$j=1,\ldots,n_\ell$.
We then set
\[
V_\ell
=
U_\ell\operatorname{diag}
(v_{1\ell}^{2},\ldots,v_{n_\ell,\ell}^{2})U_\ell^\top.
\]
The $20$ functions $g_1,\ldots,g_{20}$ are constructed
independently.
We draw $F^\star$ once and keep it fixed across all
settings and repetitions. We then standardize $F^\star$ as
\[
h(x)=\frac{F^\star(x)-m_F}{s_F},
\]
where $m_F=\mathbb E_{\mathrm{ref}}[F^\star(X)],
s_F^2=\operatorname{Var}_{\mathrm{ref}}[F^\star(X)].$
Here, $\mathbb E_{\mathrm{ref}}$ and
$\operatorname{Var}_{\mathrm{ref}}$ denote the mean
and variance over an independent reference sample
of $10^5$ observations drawn from $\mathcal N_p(0,I_p)$.

We use $q$ to specify the target proportion of hits
in the population. We consider $40$ settings,
with $q=m/N$ for $m=1,\ldots,40$ and $N=50$.
For each
$q$, define
\[
\pi(x)=\operatorname{sigmoid}(b_q+\tau h(x)),
\qquad \tau=2,
\]
where $\operatorname{sigmoid}(u)=(1+e^{-u})^{-1}$.
The parameter $\tau$ controls the scale of the true
log odds. We choose $b_q$ so that $\left|\mathbb E_{\mathrm{ref}}[\pi(X)]-q\right|
\le 10^{-8}.
$
We use the same reference sample across all settings
and repetitions.

With these quantities fixed, we run $B=1000$ independent
repetitions for each $q$.
In each repetition, we draw mutually independent
training, calibration, and candidate datasets from
the model above:
$\mathcal D_{\mathrm{pre}}$ with $n_0=2000$ observations,
$\mathcal D_{\mathrm{cal}}$ with $n=1000$ observations,
and $\mathcal D_{\mathrm{test}}$ with $N=50$ observations.

We then train a ridge logistic regression on
$\mathcal D_{\mathrm{pre}}$ using all ten raw features.
The fitted parameters
$(\hat\beta_0,\hat\beta)$ minimize
\[\frac{1}{n_0}\sum_{i=1}^{n_0}
\Bigl[
\log\!\left(1+e^{\beta_0+\beta^\top X_i}\right)
-Y_i(\beta_0+\beta^\top X_i)
\Bigr]
+\frac{\lambda_{\mathrm{reg}}}{2}\|\beta\|_2^2,\]
where the index $i$ refers to training observations,
$\lambda_{\mathrm{reg}}=0.001$, and the intercept
is not penalized.
The resulting prediction function is
\[
\hat f(x)
=
\operatorname{sigmoid}
(\hat\beta_0+\hat\beta^\top x).
\]
Note that the true log odds are nonlinear in $x$,
whereas the fitted log odds are linear in $x$.
We refit this model in every repetition and use the
same fitted model for all comparisons within that
repetition.

Finally, for the calibration and candidate observations,
we define the prediction scores
$\hat f_i:=\hat f(X_i)+\epsilon_i$,
$i=1,\ldots,n+N$, where
$\epsilon_i\stackrel{\mathrm{i.i.d.}}{\sim}
\operatorname{Unif}[0,10^{-10}]$,
independently of the data and Monte Carlo subset draws.

\subsection{Sensitivity to the Choice of $\delta$}
\label{app:delta-sensitivity}

Increasing $\delta$ may raise the lower bound $L_k$
for A-Hit or $L_N$ for B-Hit.
A larger lower bound rules out more response vectors
and may reduce the maximum oracle $p$-value over the
remaining vectors.
However, increasing $\delta$ also increases the term
added to this maximum in
\eqref{eq:extension-practical-pvalue} and
\eqref{eq:fixed-batch-practical-pvalue}.
We study how these two effects influence the
performance of A-Hit and B-Hit.

We follow the simulation setup in
Section~\ref{sec:simulation-setup} with $N=50$,
$q=0.4$, and $\alpha=0.05$.
We use Maximum as the test statistic and draw
$R=9{,}999$ random subsets.
We vary $\delta$ from $0$ to $\alpha/N=0.001$
in increments of $0.0001$.
This range ensures that $\delta$ does not exceed
the significance level of any individual test
in either procedure.
Within each of the $1{,}000$ repetitions, we use
the same data, prediction scores, and random
subsets for all values of $\delta$.

\begin{figure}[H]
    \centering
    \graphicspath{{icml/}{./}{figures/}}
    \includegraphics[width=0.76\linewidth]{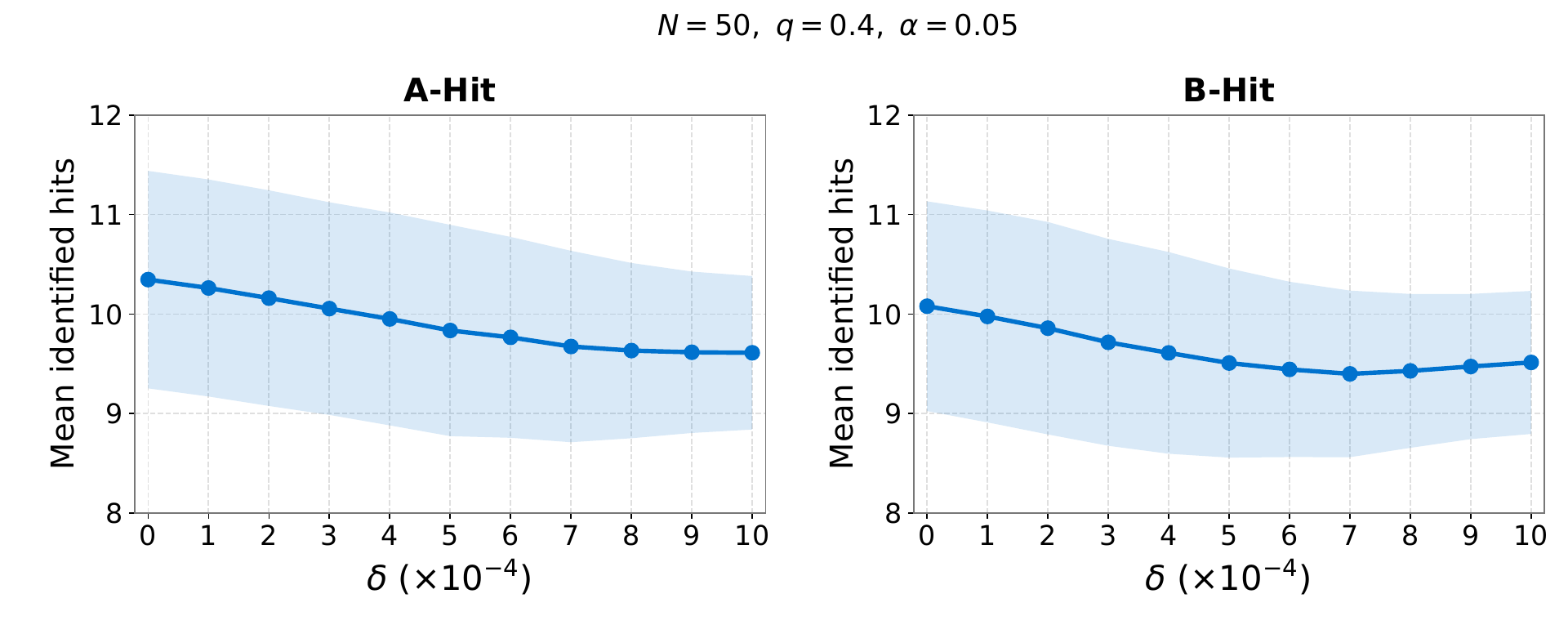}
    \caption{
    Mean number of identified hits as $\delta$ varies.
    For A-Hit (left), we run the procedure separately for
    each target $c=1,\ldots,40$ and record the largest target
    reached within $50$ candidates, or zero if none is reached.
    For B-Hit (right), we record the reported count $\hat c$.
    }
    \label{fig:delta-counts}
\end{figure}

Figure~\ref{fig:delta-counts} shows that both
procedures report the largest number of hits
on average at $\delta=0$ among the eleven values
considered.
For A-Hit, the mean reported count decreases from $10.35$ at $\delta=0$ to $9.84$
at $\delta=0.0005$ and $9.61$ at $\delta=0.001$.
For B-Hit, the mean reported count decreases
from $10.08$ at $\delta=0$ to $9.40$ at
$\delta=0.0007$ and then increases
to $9.51$ at $\delta=0.001$.

\begin{figure}[H]
    \centering
    \graphicspath{{icml/}{./}{figures/}}
    \includegraphics[width=0.76\linewidth]{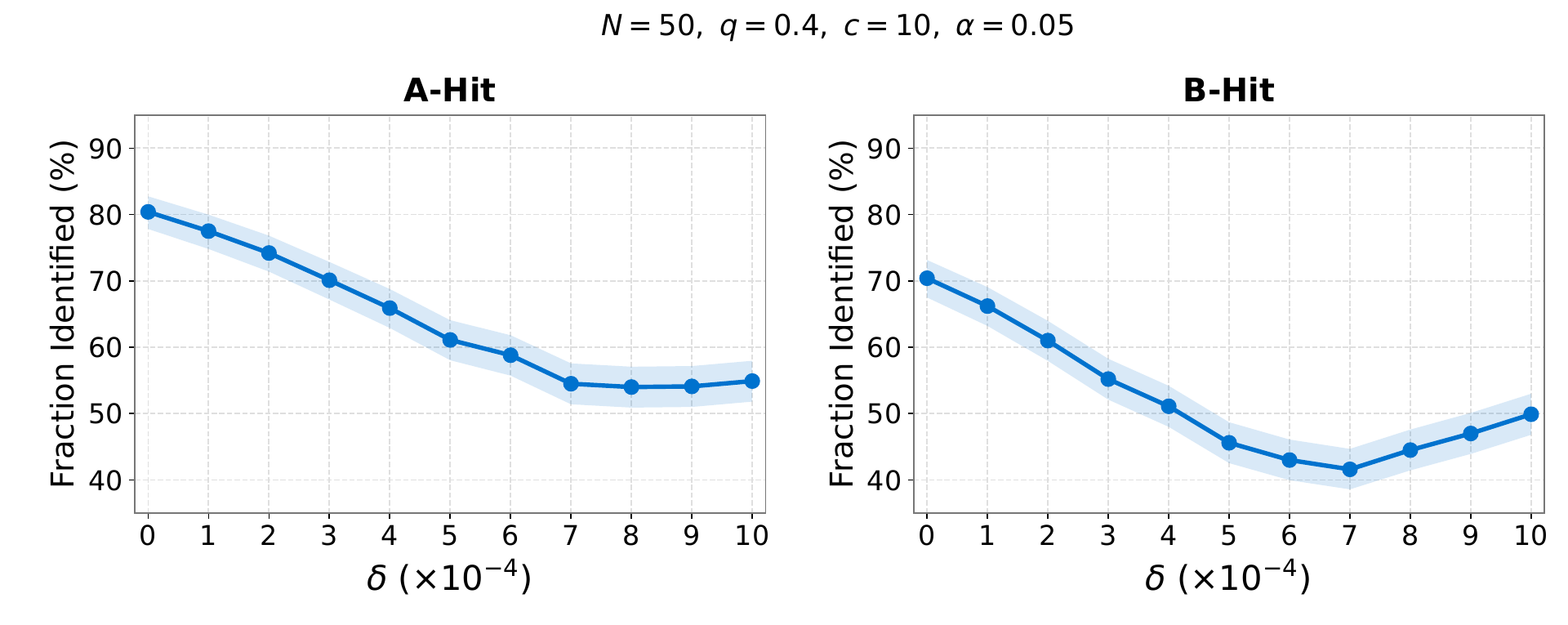}
    \caption{
    Percentage of runs in which A-Hit reaches the target
    $c=10$ within $50$ candidates (left) or B-Hit reports
    at least ten hits, $\hat c\ge 10$ (right).
    Each percentage is based on all $1{,}000$ repetitions.
    }
    \label{fig:delta-target}
\end{figure}

Figure~\ref{fig:delta-target} shows how often A-Hit
and B-Hit find sufficient evidence of at least
ten hits.
At $\delta=0$, A-Hit stops within the first $50$
candidates in $80.4\%$ of runs.
This percentage decreases to $61.1\%$ at
$\delta=0.0005$ and remains close to $54\%$
for $\delta\geq0.0007$.
For B-Hit, the percentage of runs with
$\hat c\geq10$ decreases from $70.4\%$ at
$\delta=0$ to $45.6\%$ at $\delta=0.0005$.

For B-Hit, the percentage of runs with $\hat c\geq10$
decreases to $41.6\%$ at $\delta=0.0007$ and then
rises to $49.9\%$ at $\delta=0.001$.
To understand this increase, recall that a larger
$\delta$ may lead to a larger lower bound $L_N$.
Whenever $L_N\geq10$, B-Hit can already conclude
that the batch contains at least ten hits without
computing the oracle $p$-value.
As $\delta$ increases from $0.0007$ to $0.001$,
the percentage of runs in which $L_N\geq10$
increases from $29.6\%$ to $49.9\%$.
At $\delta=0.001$, the added term $\delta$ equals
the significance level $\alpha/N$ of each test.
Any additional positive oracle $p$-value would
exceed this level, so B-Hit cannot report more
hits than the lower bound $L_N$.
Its reported hit count is therefore exactly $L_N$.

\end{document}